\documentclass[twocolumn,citeautoscript,superscriptaddress,8pt]{revtex4-2}

\usepackage{graphicx} 
\usepackage{amsmath}
\usepackage{upgreek}
\usepackage[table]{xcolor}
\usepackage{hyperref}
\usepackage[normalem]{ulem}
\hypersetup{urlcolor=blue, colorlinks=true  , linkcolor=blue, citecolor=blue}

\graphicspath{ {./figures} }

\renewcommand{\figurename}{Figure}
\makeatletter
\renewcommand{\fnum@figure}{\textbf{\figurename~\thefigure}}
\makeatother

\newcommand{\SIname}{Supplementary Section}
\newcommand{\SIentry}{\SIname~I.C}
\newcommand{\SIduration}{\SIname~I.D}
\newcommand{\SIspread}{\SIname~I.E.a}
\newcommand{\SItmsd}{\SIname~I.E.b}
\newcommand{\SIdimer}{\SIname~I.F}
\newcommand{\SIclassifiers}{\SIname~II.A}
\newcommand{\SIradial}{\SIname~II.B}
\newcommand{\SImass}{\SIname~IV.A}
\newcommand{\SIproteins}{\SIname~I.A}
\newcommand{\SIrecords}{\SIname~III.A}

\newcommand{\SIbudget}{\SIname~III.C}

\begin{document}

\title{Quantitative single-protein profiling with optical nanocavities}

\author{Heehun~Sung}
\affiliation{School of Mathematics and Physics, the University of Queensland, St.~Lucia, 4072, Australia}
\affiliation{ARC Centre of Excellence in Quantum Biotechnology, St.~Lucia, Queensland 4067, Australia}

\author{Sam~C~Scholten}
\affiliation{School of Mathematics and Physics, the University of Queensland, St.~Lucia, 4072, Australia}
\affiliation{ARC Centre of Excellence in Quantum Biotechnology, St.~Lucia, Queensland 4067, Australia}

\author{Pavlina~Sasheva}
\affiliation{School of Mathematics and Physics, the University of Queensland, St.~Lucia, 4072, Australia}
\affiliation{ARC Centre of Excellence in Quantum Biotechnology, St.~Lucia, Queensland 4067, Australia}

\author{Igor~Marinković}
\affiliation{School of Mathematics and Physics, the University of Queensland, St.~Lucia, 4072, Australia}
\affiliation{ARC Centre of Excellence in Quantum Biotechnology, St.~Lucia, Queensland 4067, Australia}

\author{Warwick~P~Bowen}
\email{w.bowen@uq.edu.au}
\affiliation{School of Mathematics and Physics, the University of Queensland, St.~Lucia, 4072, Australia}
\affiliation{ARC Centre of Excellence in Quantum Biotechnology, St.~Lucia, Queensland 4067, Australia}

\begin{abstract}
Sensors capable of rapid and sensitive single-protein profiling are desirable for molecular characterisation and classification.
Label-free approaches, such as from resonant optical sensors, offer a target-agnostic and reagent-free platform combined with exquisite sensitivity.
Prior plasmonic and photonic cavities have struggled to combine reproducible uniform field profiles that enable quantitative profiling with the small mode volumes required for high precision.
Here we explore the use of slot photonic crystal cavities for reliable protein characterisation.
These nanocavities are lithographically defined, enabling scalable fabrication with reproducible and highly uniform optical field profiles.
Their small mode volume gives the sensitivity to accurately determine a protein's excess polarisability and diffusive motion within a single transit past the sensor.
We demonstrate an accuracy limited by the protein residence time, and project that engineering extended durations would allow percent-level polarisability and diffusion profiling.
This work provides a foundation for the development of a scalable chip-based proteomics platform.
\end{abstract}
\maketitle 

%\section{Introduction}

Label-free optical platforms have achieved broad adoption in single-molecule biosensing, with applications ranging from biochemical characterisation to biophysics~\cite{sung2026, nano, Ramanvibra}.
Such approaches offer non-perturbative measurements of intrinsic molecular structure and dynamics~\cite{BSAenergy}, the convenience of a reagent-free workflow~\cite{nano}, and freedom from the photobleaching associated with fluorescence-based techniques~\cite{sung2026, doublenanohole}.
One of the more mature platforms is interferometric scattering microscopy (iSCAT), which can be employed to measure the molecular mass and oligomeric distributions within a sample solution~\cite{iscat, iscat2}.
However, iSCAT typically relies on a free-space optical microscope, limiting miniaturisation and chip integration.
Optical and plasmonic resonators provide a chip-integrable alternative, with optical field enhancement offering the potential for improved mass resolution~\cite{singleion}.

Plasmonic resonators localise the probing field to nanoscale hotspots, enabling detection of single oligonucleotides~\cite{Oligonucle}, peptides~\cite{peptide}, and even atomic ions~\cite{singleion}, with transient near-field interactions resolved at sub-microsecond timescales~\cite{nano}.
However, their highly localised near fields are sensitive to nanostructure geometry, complicating reproducible calibration across devices.
Fibre Fabry–Pérot cavities combine high finesse with micron-scale mode volumes to enable detection down to 1.2\,kDa~\cite{ffpc}, but their lack of chip-integration presents practical challenges for scalable operation~\cite{ffpcmeasure}.
Combining sensitive single-molecule detection with reproducible operation in an integrated platform therefore remains challenging.

Beyond scalability, high sensitivity optical resonator-based biosensors have typically struggled to produce quantitative sizing estimates from single molecular transits due to the `trajectory' problem: 
the measured signal depends on not only the molecule's intrinsic properties but also its trajectory through the mode~\cite{nano, estiexcess}. Recently, quantitative diffusivity estimates have been achieved by normalisation of single-transit autocorrelations using a known Fabry–Pérot mode~\cite{ffpcmeasure}. However quantitative estimates of polarisability have relied on trapping~\cite{polaresti} or averaging over many events~\cite{estiexcess}. 
The ability to obtain such estimates from single-transits would provide valuable mass-related information analogous to iSCAT, but has yet to be demonstrated.

Here, we use silicon slot photonic crystal cavities for quantitative single-protein profiling, combining high optical confinement with lithographic reproducibility and silicon-chip based fabrication.
We resolve the individual transits of three protein classes, demonstrating comparable motional bandwidths to plasmonic approaches~\cite{nano}.
We characterise signal features associated with protein mass (polarisability) and size (diffusivity) from these transit fingerprints, and assess their performance for single-protein classification. We achieve eighty-seven percent classification accuracy for three proteins that differ in hydrodynamic radius by approximately one nanometre.
The well-defined cavity geometry and optical mode allow forward simulations of the molecular signal as it diffuses through the mode profile.
We use these simulations to quantify how incomplete mode sampling and noise limit the estimates.
We find that accurate profiling is not limited by temporal resolution, but rather by the protein residence time. 
To achieve percent-level accuracy requires a one-second transit, approximately three orders of magnitude longer than achieved by free diffusion.
This work provides a framework for future progress towards an integrated, reagent-free, scalable, and quantitative proteomics platform employing photonic crystal cavities.

\begin{figure*}[ht!]
    \centering
    \includegraphics[width=\textwidth]{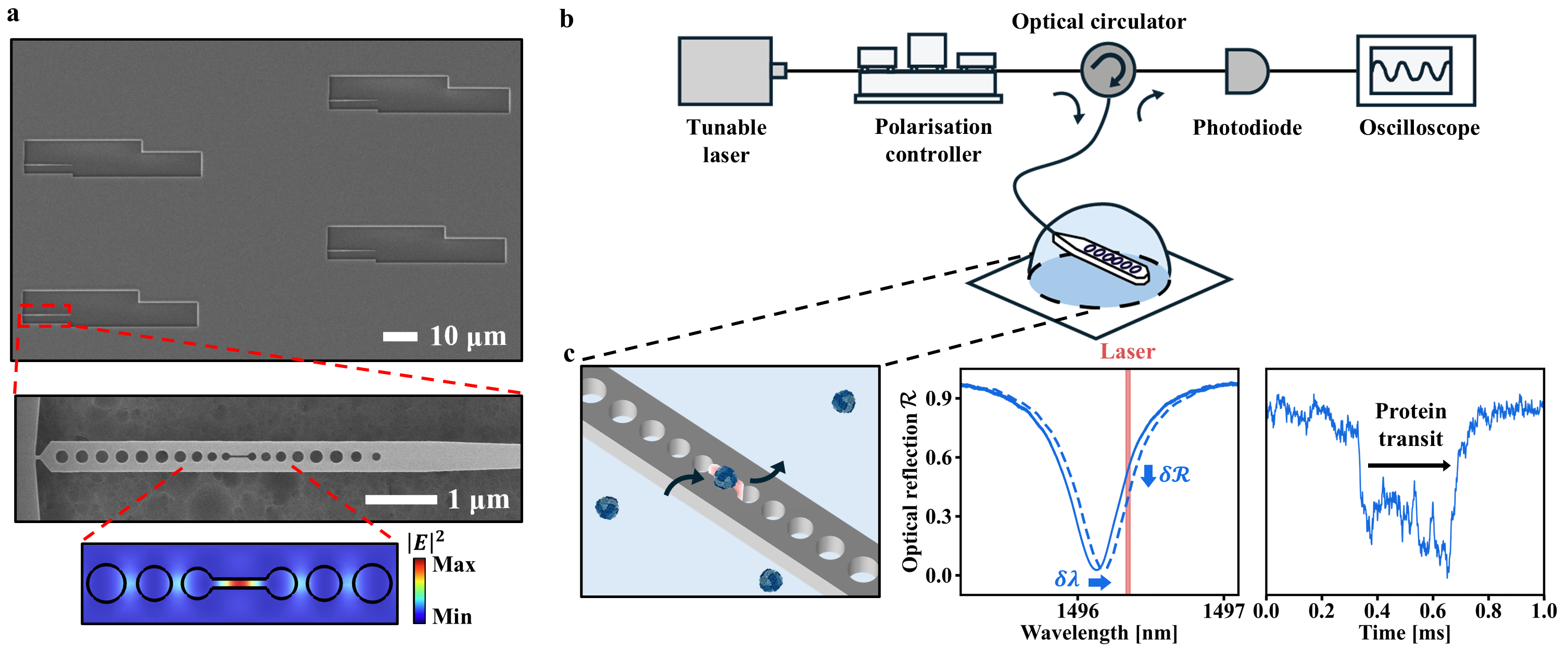} \\
    \caption{
        \textbf{Photonic crystal cavities for single-protein profiling.}
        (a)~Scanning electron microscope image of a silicon-on-insulator (SOI) chip containing arrays of slot resonators.
        A finite element method simulation shows the strong optical field confinement in the slot.
        (b)~Experimental setup for single protein detection.
        Light from a tunable laser is provided to the cavity via a tapered fibre, and the reflected light is detected via an optical circulator, photodiode, and oscilloscope.
        (c)~As proteins transit the slot (left), the cavity resonance shifts (centre).
        By monitoring the reflection tuned to the side of the fringe, the transit of the protein can be monitored (right).
        The high signal-to-noise ratio (SNR), fast temporal resolution and long duration of the transit events provide an informative fingerprint of the protein's mass and size.
        }
    \label{fig:design}
\end{figure*}

\section{Results and discussion} 

\subsection{Slot photonic crystal cavity biosensor}

To detect individual proteins, we employ a previously reported slot photonic crystal design and experimental setup (Fig.~\ref{fig:design})~\cite{sung2026}.
This system monitors the dispersive shift in the cavity resonance angular frequency $\delta \omega$ arising from the interaction between the cavity electric field $E$ and the excess polarisability $\alpha$ of the protein.
The shift is given by~\cite{shift} 
\begin{equation}
\delta \omega \propto - {1 \over V} I({\bf r})\alpha
\label{eq:shift}
\end{equation}
where $V$ is the cavity mode volume, $I({\bf r})=|E({\bf r}) / E_{\max}|^2$ is the mode intensity normalised to its maximum, and $\bf r$ is the position of the protein in three dimensions.
Since its intensity scales with excess polarisability and its temporal fluctuation depends on the protein position within the optical mode, measured signals from transits as a molecule passes through the cavity in principle contain information related to protein mass ($\alpha \propto m$)~\cite{amass} and size ($D \propto 1/r_{\mathrm{h}}$), where $m$, $D$, and $r_{\mathrm{h}}$ are the protein mass, diffusivity, and hydrodynamic radius, respectively.

\begin{figure*}[ht!]
    \centering
    \includegraphics[width=\textwidth]{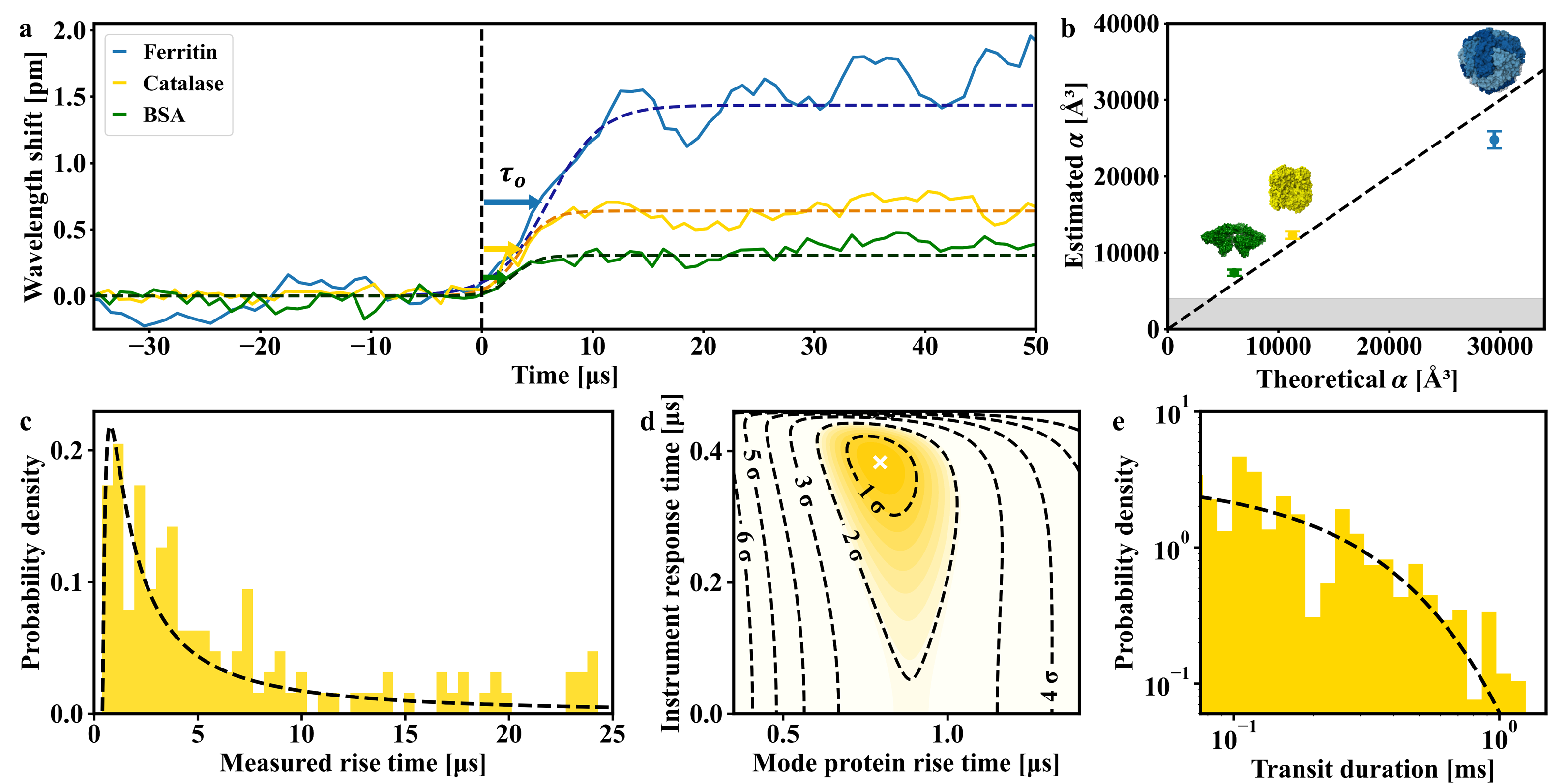}
    \caption{
    \textbf{Characterisation of protein signal amplitude, duration and bandwidth.} 
    (a)~Examples of transit entry traces for ferritin (blue), catalase (yellow), and BSA (green).
    The dashed lines represent sigmoid fits.
    (b)~Comparison between theoretical and estimated excess polarisability of all three ensemble-averaged protein classes.
    The dashed line represents agreement between theory and experiment, and the grey region representing the noise floor.
    (c)~Histogram of the measured rise times for catalase events, with a fit to a first hitting time model (dashed line).
    (d)~The impact of the finite instrument response time on the measured rise time distribution is estimated with a maximum likelihood estimation.
    The log-likelihood map is normalized to its maximum log-likelihood value, with its maximum indicated by a cross mark with an instrument response of 380\,ns limited by the oscilloscope bandwidth (see text).
    Each contour represents a confidence interval, stepping out from the mode point in units of standard deviation.
    (e)~The distribution of transit durations, demonstrating single-molecule records of up to a millisecond.
    The distribution is well fit to a first escape time model (dashed line).
    }
    \label{fig:character}
\end{figure*}

Devices were engineered to strongly confine the optical field, with a mode volume of $V \approx 0.04\,(\lambda/n)^3$, where $\lambda$ is the cavity resonance wavelength and $n$ is the refractive index of the solution.
Unlike typical photonic crystals, in which the optical field is concentrated within the cavity material~\cite{phcSi}, the field is confined to the solution inside the slot where the proteins reside, enhancing light-protein interactions and reducing thermorefractive noise.
Moreover, the highly uniform field within the slot avoids localised hotspots that might otherwise dominate protein-induced resonance fluctuations~\cite{sung2026}.

Using standard silicon-on-insulator fabrication processes, we fabricate reproducible cavity geometries. Following Ref.~\cite{sung2026}, the chip is designed to contain hundreds of suspended cavities in arrays to allow repeated measurements (Fig.~\ref{fig:design}a), with individual cavities glued to a tapered optical fibre and detached by breaking a connection tether.
We perform measurements with the cavity immersed in a droplet of clean solution (Fig.~\ref{fig:design}b), using an intermediate NaCl solution (7-12\,mM) to facilitate protein entry into the slot and avoid signal suppression at higher concentrations~\cite{sung2026, dark}.

\subsection{Characterisation of device performance}

When proteins are introduced into the solution, we observe step-like shifts as individual proteins enter and exit the cavity, accompanied by increased resonance fluctuations during the transit as the protein diffuses through the mode (Fig.~\ref{fig:design}c).
To quantify sensing performance, we initially analyse three aspects of the measured response: I.\ the sensitivity of the wavelength shift to the excess polarisability of the measured molecule, II.\ the cavity's detectable motional bandwidth, and III.\ the characteristic durations of molecule transits.
Each of these parameters enhances the capability to identify molecules, either by improving the effective mass sensitivity (I) or the amount of diffusive information (II/III) that can be acquired per-transit.
To investigate the scaling of signal characteristics with varying protein mass, we measure three proteins: holoferritin (650\,kDa average mass across varying ferrihydrite content), catalase (248\,kDa), and bovine serum albumin (BSA; 66\,kDa in monomeric form) (\SImass).

We begin by characterising the amplitude and temporal characteristics of the measured traces based on the initial `entry' section of the traces, as these are broadly independent of protein dwell time.
Figure~\ref{fig:character}a shows an example time-domain trace of measured entry events for all three proteins.
We find that proteins with higher molecular weights typically produce larger wavelength shifts, consistent with the expected mass dependence~\cite{amass}.
To determine the shift amplitude consistently, we fit each entry event to a sigmoid function.
Based on 155, 134, and 46 single-molecule events for ferritin, catalase, and BSA, respectively, we estimate $\alpha$ using Eq.~\eqref{eq:shift}.
Since the field is highly uniform within the slot, we use its spatial average in the calculation.
As shown in Fig.~\ref{fig:character}b, while individual shift amplitudes vary with the protein's entry trajectory, the mean estimates are close to the theoretical values.
The mean values are $\alpha=\{25000 \pm 1000\,\mathrm{\AA}^3, 12300 \pm 500\,\mathrm{\AA}^3, 7400 \pm 400\,\mathrm{\AA}^3 \}$, where the uncertainty represents the standard error, while the expected values are $\{29500\,\mathrm{\AA^3}, 11200\,\mathrm{\AA^3}, 6000\,\mathrm{\AA^3}\}$ for ferritin, catalase, and dimeric BSA (132\,kDa), respectively (\SIproteins). 
The observed discrepancies may reflect a difference between the simulated mean-square field and the effective mean-square field over the region where proteins can be detected. This difference varies among proteins because the minimum field strength required for detection depends on protein mass.
Monomeric BSA is expected to be below our detection limit in these measurements (4000\,$\mathrm{\AA^3}$ or 90\,kDa), and all detected transits are instead consistent with dimeric BSA (\SIdimer).

We now consider the rise time of the entry event trace, defined as the time to reach half of the shift amplitude.
The rise time reflects the timescale over which the protein reaches the optical mode through diffusion, convolved with the instrument temporal response.
Individual rise times are obtained from the preceding sigmoid fits (Fig.~\ref{fig:character}a).
Figure~\ref{fig:character}c plots the rise time distribution for catalase (see \SIentry~for all proteins), displaying a characteristic heavy tail representing proteins that follow indirect diffusive trajectories when entering the sensing region.
To isolate the instrument temporal resolution from the raw protein transit timing, we fit a model including the instrument response to the rise time distribution using maximum likelihood estimation (Fig.~\ref{fig:character}d).
The model shows good agreement with the measured distribution (black curve, Fig.~\ref{fig:character}c) and yields a mode protein rise time of $800 \pm 100$\,ns, deconvolved from the instrument response.
The fit to the ferritin data indicates an instrument response of approximately $300\pm 200$\,ns (\SIentry), consistent with the time constant of 320\,ns set by the 500\,kHz bandwidth of our digitizer.

\begin{figure*}[ht!]
    \centering
    \includegraphics[width=\textwidth]{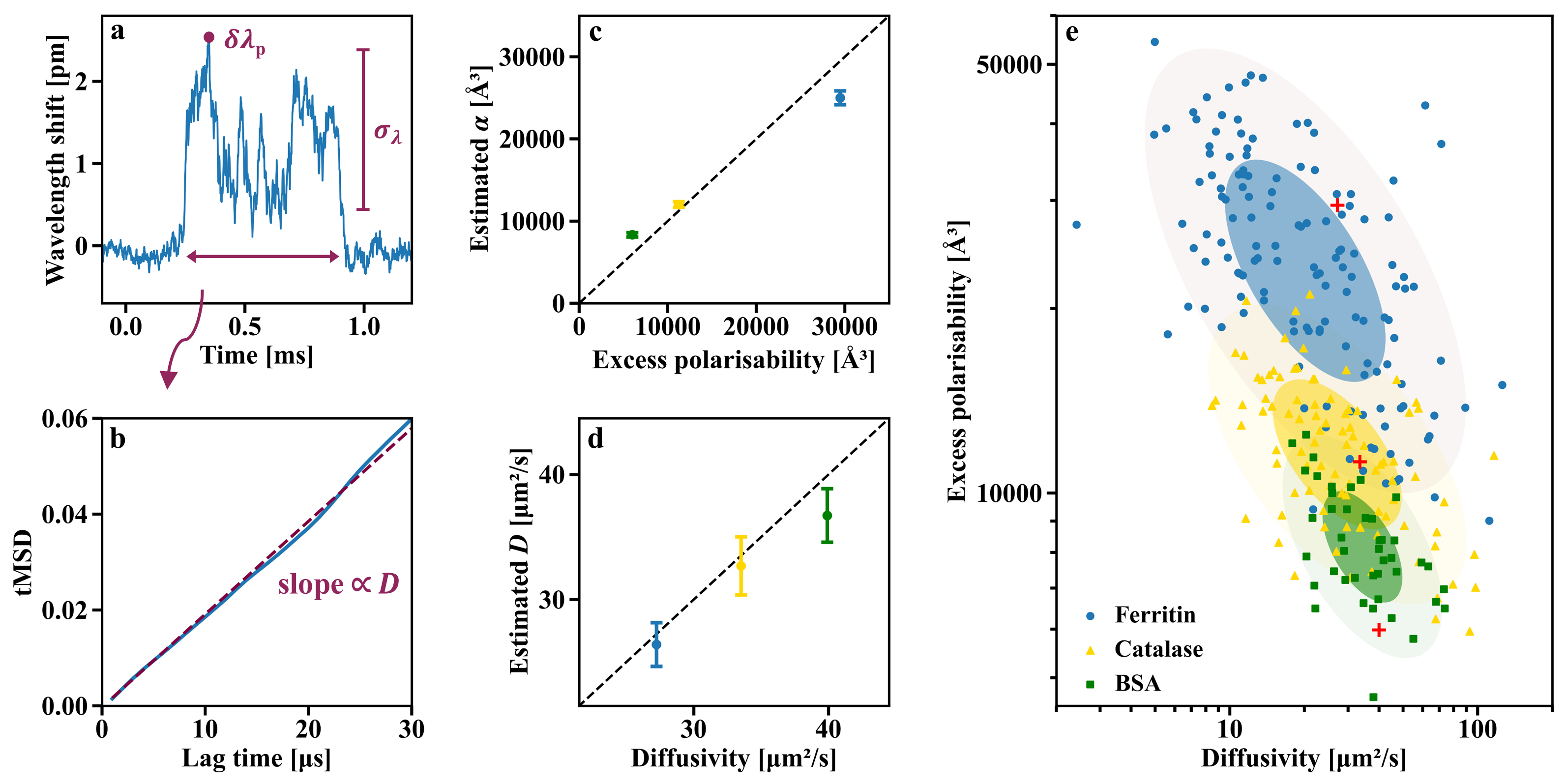}
    \hfill
    \caption{
        \textbf{Signal features for single-protein profiling.}
        (a)~Example trace of a protein transiting the mode.
        Two amplitude features are extracted from the full transit trace (shift peak $\delta \lambda_\mathrm{p}$ and shift standard deviation $\sigma_\lambda$).
        (b)~The temporal feature is obtained from the initial slope of the time-dependent mean-squared-displacement (tMSD; see text).
        Comparison between theoretical and estimates of excess polarisability (c), obtained from the shift peak, and diffusivity (d), obtained from the initial tMSD slope.
        (e)~Two-dimensional plot of individual transit events characterised by excess polarisability and diffusivity.
        The dark and light ellipses indicate the 1$\sigma$ and 2$\sigma$ classification confidence regions, respectively.
        The red cross markers indicate the theoretical values for the three proteins.
        }
    \label{fig:transit}
\end{figure*}

Before extending our analysis to the full transit traces, we characterise their durations, which define the observation window for protein motion during each transit.
Figure~\ref{fig:character}e shows the transit duration distribution for catalase.
The distribution is well described by an exponential model which is expected at longer duration events (\SIduration).
The resulting 1/e decay time is $0.30\pm0.06$\,ms, which is more than two orders of magnitude longer than the decay time previously reported for free transit through plasmonic evanescent fields at comparable motional bandwidths~\cite{nano}, due to our cavity's larger mode volume. This improves our ability to quantify both polarisability and diffusivity.

\subsection{Extracting polarisability and diffusivity from single transits}

The transit durations characterised above provide, for each event, an extended record of a single molecule's motion within the mode (Fig.~\ref{fig:transit}a).
The transits carry two complementary channels of information: the \emph{amplitude} of the resonance excursions, which scales with the excess polarisability through Eq.~\eqref{eq:shift}, and their \emph{temporal} evolution, which reflects how quickly the molecule moves through the mode profile (Fig.~\ref{fig:transit}a).
To reduce contributions from molecules that escape before fully entering the optical mode, we exclude transits shorter than 100\,$\mu$s.
We now construct single-event features associated with each of these two channels, test whether their ensemble averages follow the predicted scaling, and examine their spread on a per-event basis.

The most direct amplitude feature is the peak resonance shift $\delta\lambda_\mathrm{p}$, the largest excursion of the transit.
This measure approximates the signal a protein would produce at the position of maximum electric field, so that the excess polarisability follows directly from Eq.~\eqref{eq:shift} with the known mode volume.

The temporal channel offers an estimate of the diffusivity.
To examine temporal fluctuations independently of amplitude, we normalise the shift by its peak.
We analyse the normalised shifts using their time-averaged mean squared displacement (tMSD). The tMSDs typically exhibit a linear region at short lag times, followed by saturation as the protein probes the edges of the optical mode.
We fit the initial linear part of the tMSD, the slope of which is proportional to the protein diffusivity $D$ and the mean squared local mode gradient,
\begin{equation}
    \partial_\tau [\mathrm{tMSD}(\tau)]|_{\tau \rightarrow0} \simeq 2D\,\langle|\nabla I|^2\rangle 
\label{eq:tmsdslope}
\end{equation}
where $\tau$ is the lag time and $I$ is the mode profile from Eq.~\eqref{eq:shift}. Under the approximation that each transit uniformly samples positions across the optical mode, the gradient factor is a constant common to all proteins.
We estimate this factor to be $\langle|\nabla I|^2\rangle \approx 52\,\mu \mathrm{m}^{-2}$ from finite-element simulations of the mode profile (\SItmsd).
Deviations from this uniform-sampling limit dominate the per-event error in estimates of $D$, which we quantify below.

Averaged over events from each protein class, the estimates of $\alpha$ and $D$ agree with their theoretical values (Fig.~\ref{fig:transit}c,d).
Figure~\ref{fig:transit}e examines the individual-event estimates in this two-dimensional feature space, where their considerable spread reflects the variability of trajectories between transits.
The estimate of $\alpha$ assumes the molecule visits the highest-field region during the transit, but the molecule may not reach this region during shorter transits.
The measured peak values are also sensitive to instantaneous noise.
The estimates of $D$ are more variable than those of $\alpha$ as the former depends on both the trajectory-averaged field gradient and the inverse square of the measured peak, whereas the latter depends linearly on that peak.
Among the three proteins, ferritin exhibits a particularly broad distribution, reflecting the dependence of $\alpha$ on the ferrihydrite content of its core (\SImass).
Despite this, we achieve a mean classification accuracy of approximately 80$\%$ across the three protein classes using a simple machine learning algorithm (\SIclassifiers).

The standard deviation of the shift $\sigma_\lambda$ can serve as a complementary amplitude feature because it uses every measurement during the transit rather than relying on a single extremum.
To reduce the contribution of white noise in estimating $\sigma_\lambda$, we obtain it as $\sigma_\lambda \approx \sqrt{C(\tau_{\min})}$ where $C$ is the autocovariance at the first nonzero lag $\tau_{\min}$ (\SIspread).
From Eq.~\eqref{eq:shift}, the molecule's polarisability is connected to $\sigma_\lambda$ and the mode profile $I$ via
\begin{equation}
    \sigma_\lambda \propto \alpha \sqrt{\mathrm{Var}(I)}
\end{equation}
where the variance is evaluated over the positions sampled by the molecule.
Under the uniform-sampling approximation, $\mathrm{Var}(I)$ is fixed by the mode profile, with $\mathrm{Var}(I) \approx 0.09$ for our cavities, so $\sigma_\lambda$ provides a second estimate of $\alpha$.
The shift can also be normalised by $\sigma_\lambda$ rather than its peak before tMSD fitting, yielding a second estimate of $D$.
Using the spread- and peak-based estimates of $\alpha$ and $D$ together increases the mean classification accuracy to 87$\%$ (\SIradial).
For the present experimental transits, however, estimates based on either feature set alone have comparable accuracy.
Since both approaches are affected by incomplete mode sampling and noise, we next use simulations to determine how their relative accuracy depends on observation duration and SNR.

\subsection{Projected accuracy in the long-duration limit}

To quantify how transit duration $T$ and noise limit single-protein profiling, we simulate extended transits in which the molecule continuously samples the optical mode while confined within a chamber. We model a square chamber with a side length of 400\,nm and a point ``molecule'' undergoing two-dimensional Brownian motion within it (\SIrecords).
We use the experimental sampling rate, optical mode profile as approximated by a Gaussian fit, and $1/f$ noise spectrum, and vary SNR by scaling the added noise relative to the maximum mode response.
For each simulated duration, we estimate excess polarisability using both the shift peak and shift standard deviation, and estimate diffusivity from tMSD fitting following normalisation by either amplitude feature.
Each estimate is compared with its known simulation input to quantify its error.

\begin{figure}[ht!]
    \centering
    \includegraphics[width=\linewidth]{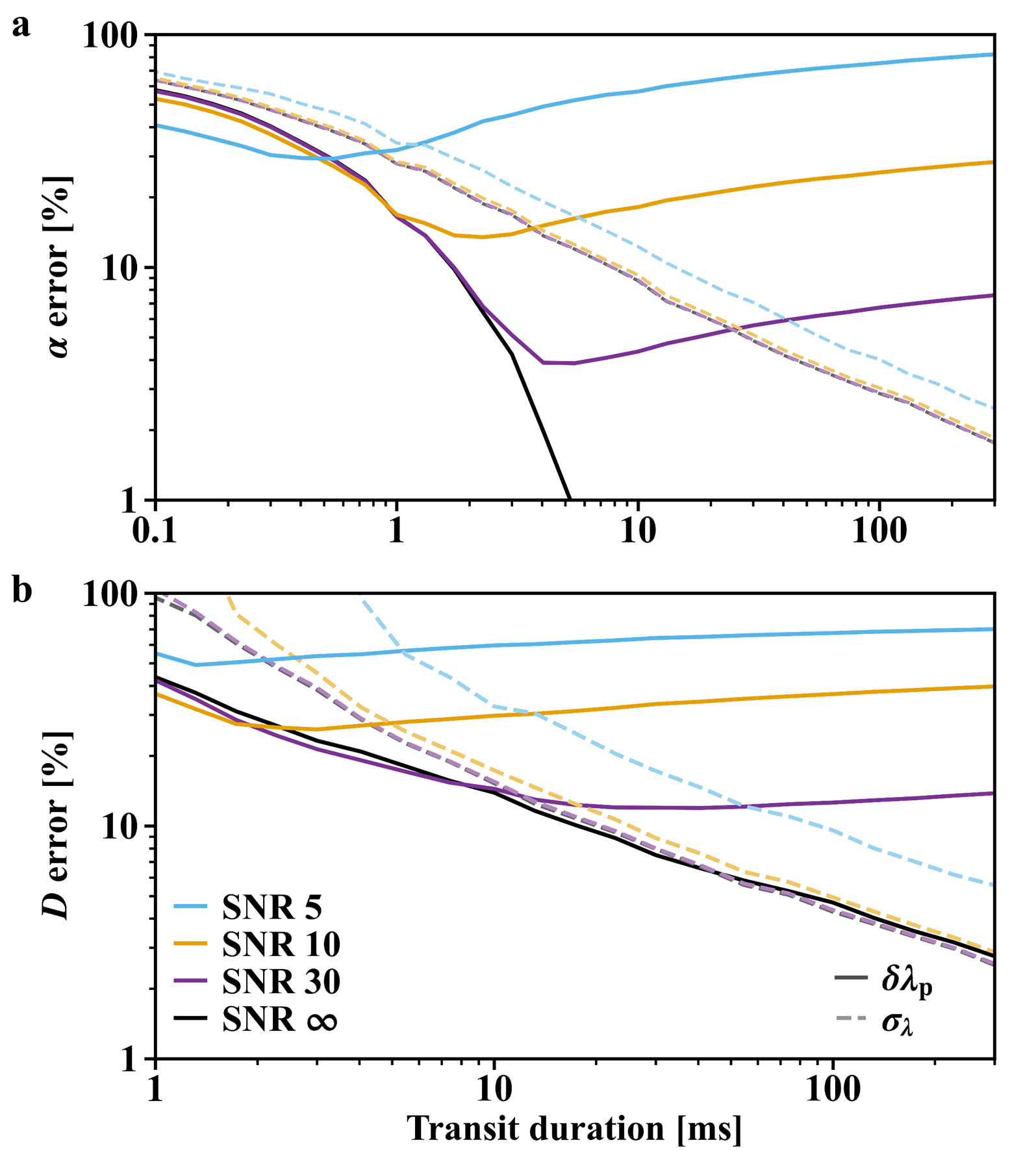}
    \hfill
    \caption{
        \textbf{Error trends on simulated transits.}
        (a)~Error in excess polarisability, using the shift peak (solid curves) and the noise-subtracted shift standard deviation (dashed curves), across noise levels and transit durations $T$.
        (b)~Error in diffusivity, estimated after normalising the shift by the shift peak (solid curves) or the shift standard deviation (dashed curves).
        In both panels, the spread-based errors scale as $T^{-1/2}$, while the peak-based estimates perform best at short durations.
        }
    \label{fig:errors}
\end{figure}

Figure~\ref{fig:errors}a compares the excess polarisability errors as a function of trace duration, for a range of signal to noise ratios (SNR; defined as maximum shift during transit divided by root mean square of a molecule-free trace).
The shift peak error is smallest at intermediate durations, with short records undersampling the mode and longer records providing more opportunities for noise to inflate the measured maximum.
At SNR 30, for example, we find that the relative error reaches a minimum of approximately 4\% at a trace duration of around 5\,ms.
At lower SNR, this minimum shifts to shorter durations, which sample the mode less completely.
The peak accuracy therefore improves more slowly with SNR than noise reduction alone would suggest.
In contrast, the $\sigma_\lambda$ error decreases with duration at each SNR, approximately as $T^{-1/2}$ between 10\,ms and 1\,s.
We see this scaling even without noise, showing that it arises from increasingly uniform mode sampling rather than the noise averaging commonly associated with root-Hz scaling.
In Fig.~\ref{fig:errors}a, the spread-based excess polarisability error (dashed curves) falls below the peak-based error (solid curves) at an SNR-dependent crossover duration.
Experimental transits have durations below this crossover, supporting the use of the peak estimate in the previous section, whereas future devices engineered for longer dwell times would instead favour $\sigma_\lambda$.

Figure~\ref{fig:errors}b shows the same comparison for the diffusivity.
The geometric factor in Eq.~\eqref{eq:tmsdslope} is constant under uniform mode sampling, but short records do not reach this limit.
As sampling improves, the spread-normalised error falls with duration $T$ approximately as $T^{-1/2}$, as in the amplitude case, and drops below the peak-normalised error.
The two estimates cross near 12\,ms when the SNR=30 and near 5\,ms under SNR~10 and 5, with one-second errors of 15\%, 41\%, and 71\% for the peak method and 1.5\%, 1.7\%, and 3.2\% for the spread method (\SIbudget).
Thus, an appropriately engineered photonic crystal sensor may be capable of resolving $\alpha$ and $D$ to $\approx 1$\% in a one-second transit.

We plot absolute durations as they provide recording requirements for our experimental geometry.
More generally employing the dimensionless duration $T/\tau_w$, where $\tau_w=\ell^2/D$ is the characteristic diffusion time across the mode width $\ell$, defined as the Gaussian standard deviation of the intensity profile, enables comparison across geometries and diffusivities.
For a free transit, enlarging the mode increases both the transit duration and $\tau_w$, leaving this sampling measure unchanged.
Retaining each molecule within the sensor for longer instead increases $T$ at fixed $\tau_w$, improving mode sampling, while noise reduction provides a complementary reduction in error.
Improved accuracy can therefore primarily be achieved through dwell-time engineering and noise reduction.

\section{Conclusion} 

In conclusion, we have detected single proteins in free solution using slot photonic crystal cavities, and characterised these cavities for quantitative protein profiling, extracting both the excess polarisability (proportional to mass~\cite{amass}) and the diffusivity from individual protein transits.
To our knowledge this is the first quantitative on-chip characterisation of freely diffusing proteins.
Ensemble estimates agree with theoretical values, but the per-event errors remain large even with the high field uniformity of a slot photonic crystal and are dominated by the path each molecule takes through the mode.
Despite high per-event spread, we demonstrate a simple classification scheme separates three protein classes (ferritin, catalase, and dimeric BSA) with 87\% accuracy.
Simulations across residence time and noise decompose the error components and project percent-level profiling is achievable for longer transits with a higher SNR.

Future engineering developments for higher SNR and longer residence times could enable practical single-molecule fingerprinting. Measurement SNR could be improved via a reduction in mode volume, as has been demonstrated with self-assembled photonic crystal cavities~\cite{slotsmall}, or alternatively by reducing the thermorefractive fluctuations that set the sensor noise floor.
Alternative cavity materials such as silicon nitride carry far smaller thermo-optic coefficients~\cite{siNitride}, whilst retaining fabrication scalability.
Various methods could be used to engineer improved residence times.
Retention via applied electrostatic fields, as in electrokinetic or ABEL-trap microfluidic configurations~\cite{electrokinetic, ABELtrap}, have broad uptake in fluorescence measurements for extending the observation window by orders of magnitude.
Confinement could also be achieved using an entropic trap~\cite{entropic}.

Future measurement of multiple cavity modes in parallel, or hybrid scattering/fluorescence measurement, may allow a further improvement in mechanical or algorithmic trajectory correction.
Lithographically defined in array format, these devices offer the potential for a scalable route to reagent-free, high-throughput proteomics.

\section{Methods} 

\subsection{Fabrication}

Following previously established protocols, the slot devices were fabricated on a $15\times 15~\text{mm}^2$ silicon-on-insulator (SOI) chip with a 220\,nm thick silicon device layer.
The fabrication process began with electron-beam lithography, where an electron-beam resist (ARP 6200.09, Allresist) was spin-coated at 1000\,rpm and baked at $\text{180}^{\circ}$C for 2\,min.
Device patterns were then written using an electron-beam pattern generator (EBPG 5150, Raith GmbH) operated at an accelerating voltage of 100\,kV with a dose of $360\,\mu\text{C/cm}^2$.
Following exposure, the patterns were developed in an amyl acetate based developer (AR 600-546, Allresist) for 60\,s, followed by rinsing in o-xylene and isopropyl alcohol (IPA).
Subsequently, the silicon layer was etched via inductively coupled plasma reactive ion etching (ICP-RIE) system (PlasmaPro 100 Cobra, Oxford Instruments) using a CHF$_3$/SF$_6$ gas mixture.
After removing the residual resist with O$_2$ plasma cleaning, the devices were finally suspended by etching the underlying SiO$_2$ layer using vapour HF.

\subsection{Experimental set-up}

As in previous experiments, an optical field with a power of 5\,mW was generated on the red detuned side of the cavity resonance using a tunable laser source (TSL-770, Santec).
Using a photodetector (PDA 10CS-EC, Thorlabs), the reflected optical signal was converted to photocurrent with a 775\,kHz bandwidth.
The converted signal was monitored and recorded using an oscilloscope (RTE1000, Rohde $\&$ Schwarz).
Data was acquired at a rate of 1\,GS/s and an analog bandwidth of 500\,kHz.
Finally, the wavelength shift was calibrated using the laser's internal reference.

\subsection{Protein preparation and measurement}

Ferritin from equine spleen (F4503, Sigma-Aldrich) and  catalase from human erythrocytes (C3556, Sigma-Aldrich) were supplied in saline and Tris-buffered solution, respectively, while bovine serum albumin (BSA, A7030, Sigma-Aldrich) was provided as a lyophilized powder.
Before each experiment, the lyophilized BSA was reconstituted in a 10\,mM NaCl (SA046, Chem-supply) heavy water (D$_2$O, 99.9$\%$, Novachem) solution.
All proteins were stored according to the manufacturer's guidelines.
For each experiment, fresh working solutions were prepared using filter-sterilized heavy water.
Typically, 250-300\,$\mu$L of a 10--15\,mM NaCl heavy water solution was pipetted onto a clean coverslip.
Before introducing the protein, background noise was recorded in this prepared solution.
For ferritin measurements, the final solution contained 1\,nM ferritin in 11.4\,mM NaCl.
For catalase and BSA, the final concentrations were 1\,nM catalase in 7.14\,mM NaCl and 5\,nM BSA in 8.57\,mM NaCl, respectively.

\section*{Associated content} 

\subsection*{Supporting information} 

Supplementary information

\section*{Author information} 

\subsection*{Author contributions} 

W.P.B. conceived and supervised this research.
H.S. and I.M. fabricated the devices.
H.S. performed the experiments and data analysis.
S.C.S conducted diffusion simulations and analysed the results.
P.S. performed mass photometry measurements. 
W.P.B., H.S., and S.C.S. wrote the manuscript with input from all authors. 

\subsection*{Funding} 

This work was supported by the Australian Research Council Centre of Excellence in Quantum Biotechnology (QUBIC, CE230100021), and the Air Force Office of Scientific Research (AFOSR, FA9550-20-1-0391).

\subsection*{Notes}

The authors declare no competing financial interest.

\section*{References} 
\bibliography{reference}

@article{sung2026,
  title={Sub-microsecond conformational dynamics in an optical nanocavity},
  author={Sung, Heehun and Scholten, Sam C and Sasheva, Pavlina and Marinkovic, Igor and Bowen, Warwick P},
  journal={arXiv preprint arXiv:2607.15925},
  year={2026}
}

@article{nano,
  title={Nanosecond time scale transient optoplasmonic detection of single proteins},
  author={Baaske, Martin D and Asgari, Nasrin and Punj, Deep and Orrit, Michel},
  journal={Science Advances},
  volume={8},
  number={2},
  pages={eabl5576},
  year={2022},
  publisher={American Association for the Advancement of Science}
}

@article{Ramanvibra,
  title={Probing the Raman-active acoustic vibrations of nanoparticles with extraordinary spectral resolution},
  author={Wheaton, Skyler and Gelfand, Ryan M and Gordon, Reuven},
  journal={Nature Photonics},
  volume={9},
  number={1},
  pages={68--72},
  year={2015},
  publisher={Nature Publishing Group UK, London}
}

@article{BSAenergy,
  title={Energy landscape of conformational changes for a single unmodified protein},
  author={Peters, Matthew and Zhao, Tianyu and George, Sherin and Truong, Viet Giang and Nic Chormaic, S{\'\i}le and Ying, Cuifeng and Nome, Ren{\'e} A and Gordon, Reuven},
  journal={npj Biosensing},
  volume={1},
  number={1},
  pages={14},
  year={2024},
  publisher={Nature Publishing Group UK London}
}

@article{iscat,
  title={Interferometric scattering microscopy},
  author={Young, Gavin and Kukura, Philipp},
  journal={Annual Review of Physical Chemistry},
  volume={70},
  number={1},
  pages={301--322},
  year={2019},
  publisher={Annual Reviews}
}

@article{iscat2,
  title={Interferometric scattering microscopy},
  author={Ginsberg, Naomi S and Hsieh, Chia-Lung and Kukura, Philipp and Piliarik, Marek and Sandoghdar, Vahid},
  journal={Nature Reviews Methods Primers},
  volume={5},
  number={1},
  pages={23},
  year={2025},
  publisher={Nature Publishing Group UK, London}
}

@article{singleion,
  title={Single-atomic-ion detection with plasmon-enhanced whispering-gallery-mode microlasers},
  author={Vartabi Kashanian, Samir and Vollmer, Frank},
  journal={Nature Photonics},
  volume={20},
  pages={404--412},
  year={2026},
  publisher={Nature Publishing Group UK, London}
}

@article{Oligonucle,
  title={Single-molecule nucleic acid interactions monitored on a label-free microcavity biosensor platform},
  author={Baaske, Martin D and Foreman, Matthew R and Vollmer, Frank},
  journal={Nature Nanotechnology},
  volume={9},
  number={11},
  pages={933--939},
  year={2014},
  publisher={Nature Publishing Group UK London}
}

@article{ffpc,
  title={Label-free detection and profiling of individual solution-phase molecules},
  author={Needham, Lisa-Maria and Saavedra, Carlos and Rasch, Julia K and Sole-Barber, Daniel and Schweitzer, Beau S and Fairhall, Alex J and Vollbrecht, Cecilia H and Wan, Sushu and Podorova, Yulia and Bergsten, Anders J and others},
  journal={Nature},
  volume={629},
  number={8014},
  pages={1062--1068},
  year={2024},
  publisher={Nature Publishing Group UK London}
}

@article{ffpcmeasure,
  title={Accurate single-nanoparticle sizing down to 3 nm with an optofluidic microcavity},
  author={Palkhivala, Shalom and Kohler, Larissa and Ritschel, Christian and Feldmann, Claus and Hunger, David},
  journal={ACS Nano},
  volume={19},
  number={45},
  pages={39320},
  year={2025}
}

@article{phcSi,
  title={Single particle detection in CMOS compatible photonic crystal nanobeam cavities},
  author={Quan, Qimin and Floyd, Daniel L and Burgess, Ian B and Deotare, Parag B and Frank, Ian W and Tang, Sindy KY and Ilic, Rob and Loncar, Marko},
  journal={Optics Express},
  volume={21},
  number={26},
  pages={32225--32233},
  year={2013},
  publisher={Optical Society of America}
}

@article{estiexcess,
  title={Thermo-optoplasmonic single-molecule sensing on optical microcavities},
  author={Toropov, Nikita A and Houghton, Matthew C and Yu, Deshui and Vollmer, Frank},
  journal={ACS Nano},
  volume={18},
  number={27},
  pages={17534},
  year={2024}
}

@article{peptide,
  title={Fringe dielectrophoresis nanoaperture optical trapping with order of magnitude speed-up for unmodified proteins},
  author={Babaei, Elham and Wright, Demelza and Gordon, Reuven},
  journal={Nano Letters},
  volume={23},
  number={7},
  pages={2877--2882},
  year={2023},
  publisher={ACS Publications}
}

@article{polaresti,
  title={Tracking Brownian motion in three dimensions and characterization of individual nanoparticles using a fiber-based high-finesse microcavity},
  author={Kohler, Larissa and Mader, Matthias and Kern, Christian and Wegener, Martin and Hunger, David},
  journal={Nature Communications},
  volume={12},
  number={1},
  pages={6385},
  year={2021},
  publisher={Nature Publishing Group UK, London}
}

@article{slotsmall,
  title={Self-assembled photonic cavities with atomic-scale confinement},
  author={Babar, Ali Nawaz and Weis, Thor August Schimmell and Tsoukalas, Konstantinos and Kadkhodazadeh, Shima and Arregui, Guillermo and Vosoughi Lahijani, Babak and Stobbe, S{\o}ren},
  journal={Nature},
  volume={624},
  number={7990},
  pages={57--63},
  year={2023},
  publisher={Nature Publishing Group UK London}
}

@article{siNitride,
  title={Measurements of the refractive indices and thermo-optic coefficients of Si3N4 and SiO x using microring resonances},
  author={Arbabi, Amir and Goddard, Lynford L},
  journal={Optics Letters},
  volume={38},
  number={19},
  pages={3878--3881},
  year={2013},
  publisher={Optical Society of America}
}

@article{electrokinetic,
  title={Electrokinetic trapping at the one nanometer limit},
  author={Fields, Alexander P and Cohen, Adam E},
  journal={Proceedings of the National Academy of Sciences},
  volume={108},
  number={22},
  pages={8937--8942},
  year={2011},
  publisher={National Academy of Sciences}
}

@article{ABELtrap,
  title={Method for trapping and manipulating nanoscale objects in solution},
  author={Cohen, Adam E and Moerner, WE},
  journal={Applied Physics Letters},
  volume={86},
  number={9},
  pages={093109},
  year={2005},
  publisher={AIP Publishing}
}

@article{entropic,
  title={Entropic trapping of macromolecules by mesoscopic periodic voids in a polymer hydrogel},
  author={Liu, Lei and Li, Pusheng and Asher, Sanford A},
  journal={Nature},
  volume={397},
  number={6715},
  pages={141--144},
  year={1999},
  publisher={Nature Publishing Group UK, London}
}

@article{shift,
  title={Shift of whispering-gallery modes in microspheres by protein adsorption},
  author={Arnold, S and Khoshsima, M and Teraoka, Iwao and Holler, S and Vollmer, F},
  journal={Optics Letters},
  volume={28},
  number={4},
  pages={272--274},
  year={2003},
  publisher={Optica Publishing Group}
}

@article{dark,
   author = {Mauranyapin, NP and Madsen, LS and Taylor, MA and Waleed, M and Bowen, WP},
   title = {Evanescent single-molecule biosensing with quantum-limited precision},
   journal = {Nature Photonics},
   volume = {11},
   number = {8},
   pages = {477-481},
   ISSN = {1749-4885},
   year = {2017},
   type = {Journal Article}
}

@article{amass,
  title={Size-exclusion chromatography with on-line light-scattering, absorbance, and refractive index detectors for studying proteins and their interactions},
  author={Wen, Jie and Arakawa, Tsutomu and Philo, John S},
  journal={Analytical Biochemistry},
  volume={240},
  number={2},
  pages={155--166},
  year={1996},
  publisher={Elsevier}
}

@article{ferrR,
  title={Evidence for non-DLVO hydration interactions in solutions of the protein apoferritin},
  author={Petsev, Dimiter N and Vekilov, Peter G},
  journal={Physical Review Letters},
  volume={84},
  number={6},
  pages={1339},
  year={2000},
  publisher={APS}
}

@article{ferrR2,
  title={Ferritin at different iron loading: From biological to nanotechnological applications},
  author={Ricci, Caterina and Abbandonato, Gerardo and Giannangeli, Matteo and Matthews, Lauren and Alm{\'a}sy, L{\'a}szl{\'o} and Sartori, Barbara and Podest{\`a}, Alessandro and Caselli, Alessandro and Boffi, Alberto and Thiel, Gerhard and others},
  journal={International Journal of Biological Macromolecules},
  volume={276},
  pages={133812},
  year={2024},
  publisher={Elsevier}
}

@article{BSAR,
  title={Characterization of globular protein solutions by dynamic light scattering, electrophoretic mobility, and viscosity measurements},
  author={Jachimska, Barbara and Wasilewska, Monika and Adamczyk, Zbigniew},
  journal={Langmuir},
  volume={24},
  number={13},
  pages={6866--6872},
  year={2008},
  publisher={ACS Publications}
}

@article{water,
  title={Linear refractive index and absorption measurements of nonlinear optical liquids in the visible and near-infrared spectral region},
  author={Kedenburg, Stefan and Vieweg, Marius and Gissibl, Timo and Giessen, Harald},
  journal={Optical Materials Express},
  volume={2},
  number={11},
  pages={1588--1611},
  year={2012},
  publisher={Optica Publishing Group}
}

@article{shift1,
  title={Shift of whispering-gallery modes in microspheres by protein adsorption},
  author={Arnold, S and Khoshsima, M and Teraoka, Iwao and Holler, S and Vollmer, F},
  journal={Optics Letters},
  volume={28},
  number={4},
  pages={272--274},
  year={2003},
  publisher={Optica Publishing Group}
}

@article{shift2,
  title={Theory of resonance shifts in TE and TM whispering gallery modes by nonradial perturbations for sensing applications},
  author={Teraoka, Iwao and Arnold, Stephen},
  journal={JOSA B},
  volume={23},
  number={7},
  pages={1381--1389},
  year={2006},
  publisher={Optica Publishing Group}
}

@article{doublenanohole,
  title={Optical trapping of a single protein},
  author={Pang, Yuanjie and Gordon, Reuven},
  journal={Nano Letters},
  volume={12},
  number={1},
  pages={402--406},
  year={2012},
  publisher={ACS Publications}
}

@book{d2oeta,
  title={Materials Handbook: A Concise Desktop Reference},
  author={Cardarelli, François},
  year={2008},
  publisher={Springer, London}
}

@book{jackson,
  title={Classical Electrodynamics},
  author={Jackson, John David},
  year={2021},
  publisher={John Wiley \& Sons}
}

@article{protein,
  title={The determination of thickness and surface mass density of mesothick immunoprecipitate layers by null ellipsometry and protein 125iodine labeling},
  author={Benesch, Johan and Askendal, Agneta and Tengvall, Pentti},
  journal={Journal of Colloid and Interface Science},
  volume={249},
  number={1},
  pages={84--90},
  year={2002},
  publisher={Elsevier}
}

@article{density,
  title={Average protein density is a molecular-weight-dependent function},
  author={Fischer, Hannes and Polikarpov, Igor and Craievich, Aldo F},
  journal={Protein Science},
  volume={13},
  number={10},
  pages={2825--2828},
  year={2004},
  publisher={Wiley Online Library}
}

@article{sigmoid,
  title={Calculation of threshold and saturation points of sigmoidal baroreflex function curves},
  author={McDowall, Lachlan M and Dampney, Roger AL},
  journal={American Journal of Physiology-Heart and Circulatory Physiology},
  volume={291},
  number={4},
  pages={H2003--H2007},
  year={2006},
  publisher={American Physiological Society}
}

@article{cataR,
   author = {Axelsson, Inge},
   title = {Characterization of proteins and other macromolecules by agarose gel chromatography},
   journal = {Journal of Chromatography A},
   volume = {152},
   number = {1},
   pages = {21-32},
   ISSN = {0021-9673},
   year = {1978},
   type = {Journal Article}
}

@article{firstser,
  title={A first look at first-passage processes},
  author={Redner, Sidney},
  journal={Physica A: Statistical Mechanics and its Applications},
  volume={631},
  pages={128545},
  year={2023},
  publisher={Elsevier}
}

@article{mminter,
  title={Single-molecule nucleic acid interactions monitored on a label-free microcavity biosensor platform},
  author={Baaske, Martin D and Foreman, Matthew R and Vollmer, Frank},
  journal={Nature Nanotechnology},
  volume={9},
  number={11},
  pages={933--939},
  year={2014},
  publisher={Nature Publishing Group UK London}
}

\end{document}

\ifdefined\SIstandalone
\title{\normalsize Supplementary information:\\
  Quantitative single-protein profiling with optical nanocavities}

\author{Heehun~Sung}
\affiliation{School of Mathematics and Physics, the University of Queensland, St. Lucia, 4072, Australia}
\affiliation{ARC Centre of Excellence in Quantum Biotechnology, St. Lucia, Queensland 4067, Australia}

\author{Sam~C~Scholten}
\affiliation{School of Mathematics and Physics, the University of Queensland, St. Lucia, 4072, Australia}
\affiliation{ARC Centre of Excellence in Quantum Biotechnology, St. Lucia, Queensland 4067, Australia}

\author{Pavlina~Sasheva}
\affiliation{School of Mathematics and Physics, the University of Queensland, St. Lucia, 4072, Australia}
\affiliation{ARC Centre of Excellence in Quantum Biotechnology, St. Lucia, Queensland 4067, Australia}

\author{Igor~Marinković}
\affiliation{School of Mathematics and Physics, the University of Queensland, St. Lucia, 4072, Australia}
\affiliation{ARC Centre of Excellence in Quantum Biotechnology, St. Lucia, Queensland 4067, Australia}

\author{Warwick~P~Bowen}
\affiliation{School of Mathematics and Physics, the University of Queensland, St. Lucia, 4072, Australia}
\affiliation{ARC Centre of Excellence in Quantum Biotechnology, St. Lucia, Queensland 4067, Australia}

\maketitle
\begingroup\makeatletter
\def\@hangfroms@section#1#2{#1\small #2}
\tableofcontents
\endgroup
\else

\setcounter{figure}{0}
\renewcommand{\thefigure}{S\arabic{figure}}
\setcounter{section}{0}
\renewcommand{\thesection}{\Roman{section}}
\renewcommand{\thesubsection}{\Alph{subsection}}
\renewcommand{\thesubsubsection}{\alph{subsubsection}}
\fi

\makeatletter
\renewcommand{\p@subsection}{\thesection.}
\renewcommand{\p@subsubsection}{\thesection.\thesubsection.}
\makeatother

\newpage
\section{Feature extraction from protein traces}
\label{sec:1}

We observe shifts in the resonance frequency as proteins in solution freely diffuse through the optical mode.
In this section, we discuss the analysis of the observed signals.

\subsection{Resonance wavelength shift} 
\label{sec:shift}

Proteins within the optical mode perturb the local refractive index distributions, inducing a shift in the resonance angular frequency $\delta \omega$. 
According to first-order perturbation theory~\cite{shift1, shift2}, this shift is given by
\begin{align}
{\delta \omega \over \omega_0} &= -{\alpha |E(\vec{r}) |^2 \over 2 \int \epsilon |E|^2 dV}
\end{align}
where $\omega_0$ is the bare angular frequency, $\alpha$ is the excess polarisability of the protein, $\vec{E}$ is the electric field distribution of the unperturbed mode, $\vec{r}$ is the position of the protein, and $\epsilon$ is the permittivity. 
Using the cavity mode volume defined as \begin{align}
V_\mathrm{m}={\int \epsilon |E|^2 dV \over \mathrm{max}(\epsilon |E|^2)}
\end{align}
the relative resonance shift becomes
\begin{align}
{\delta \omega \over \omega_0} = -{I(\vec{r}) \over 2 V_\mathrm{m} \epsilon_\mathrm{max}} \alpha
\label{eq:shift}
\end{align}
where $\epsilon_\mathrm{max}$ is the local permittivity at the electric field maximum  $E_\mathrm{max}$, which occurs in heavy water in our cavity ($\epsilon_{\mathrm{D_2O}} = 78 \epsilon_0$~\cite{d2oeta}), $\epsilon_0$ is the vacuum permittivity, and $I(\vec{r}) = |E(\vec{r}) / E_\mathrm{max}|^2$.
Eq.~\eqref{eq:shift} allows us to estimate the protein's excess polarisability, which is proportional to the protein's mass~\cite{amass}. The excess polarisability for a spherical dielectric protein is~\cite{jackson}
\begin{align}
\alpha &= {3 m \epsilon_m(\omega_0) \over \rho} {n_p^2-n_m^2 \over n_p^2+2n_m^2}
\end{align}
where $m$ is the mass of the protein, $\epsilon_m(\omega_0) \simeq \epsilon_0 n^2_m$ is the optical permittivity of the medium, $\rho$ is the density of the protein ($\rho=$1.35\,g/ml~\cite{density}), $n_p$ is the refractive index of the protein ($n_p=$1.5~\cite{protein}), and $n_m$ is the refractive index of the medium ($n_{\text{D${}_2$O}} = 1.32$~\cite{water}). 
The theoretical excess polarizabilities are $\alpha = \{29500\,\mathrm{\AA}^3, 11200\,\mathrm{\AA}^3, 3000\,\mathrm{\AA}^3, 6000\,\mathrm{\AA}^3 \}$ for holoferritin (650\,kDa, averaged across varying ferrihydrite content), catalase (248\,kDa), bovine serum albumin (BSA, 66\,kDa), and dimeric BSA (132\,kDa), respectively.

We define a detectable transit as one whose peak wavelength shift exceeds three times the baseline noise standard deviation $\sigma_\mathrm{n}$. We calculate $\sigma_\mathrm{n}$ after applying a 100\,Hz high-pass filter because signals associated with the hard protein layer dominate below approximately 100\,Hz~\cite{sung2026}. 
The resulting noise threshold is typically $3\sigma_\mathrm{n} \approx0.3$\,pm, which corresponds to approximately 4000\,\AA${}^3$ (90\,kDa) for a protein positioned at the maximum electric field.

\subsection{Event rate} 
\label{sec:eventrate}

We first analyse the rate of the resonance shift events. If the shifts arise from individual proteins, the event rate would increase with protein concentration. 
The number of events $N$ observed in time $t$ follows a Poisson distribution~\cite{mminter}
\begin{align}
P_\mathrm{poi}(N,t)={(\nu t)^{N} \over N!} e^{-\nu t}
\end{align}
where $\nu$ is the event rate. Since the probability of observing at least one event in time $t$ is $P_\mathrm{one}(t) = 1 - P_\mathrm{poi}(N\!=\!0,t)$, the probability density function of the waiting time until the next event $t_\mathrm{wait}$ is
\begin{align}
p_\mathrm{one}(t_\mathrm{wait}) = {d P_\mathrm{one} \over d t_\mathrm{wait}} = \nu e^{-\nu t_\mathrm{wait}}.
\end{align} 
To fit the waiting time model, we use maximum log-likelihood estimation (MLE) by solving
\begin{align}
\nabla_{\boldsymbol{\theta}} l(\boldsymbol{\theta}_\mathrm{MLE}) = 0
\end{align}
where $l(\boldsymbol{\theta}) = \sum^N_{i=1} \ln p(x_i | \boldsymbol{\theta})$ is the log-likelihood function and $\boldsymbol{\theta}$ is the parameter vector to be estimated. For the waiting time model, the log-likelihood function is $l_t(\nu) = N\ln \nu - \sum^N_{i=1} \nu t_{\mathrm{wait},i}$. 
The maximum log-likelihood estimate of the event rate is therefore
\begin{align}
\nu_{\mathrm{MLE}} = {N \over \sum_{i=1}^N t_{\mathrm{wait},i}}.
\end{align}
\begin{figure*}[ht!]
    \centering
    \includegraphics[width=0.7\textwidth]{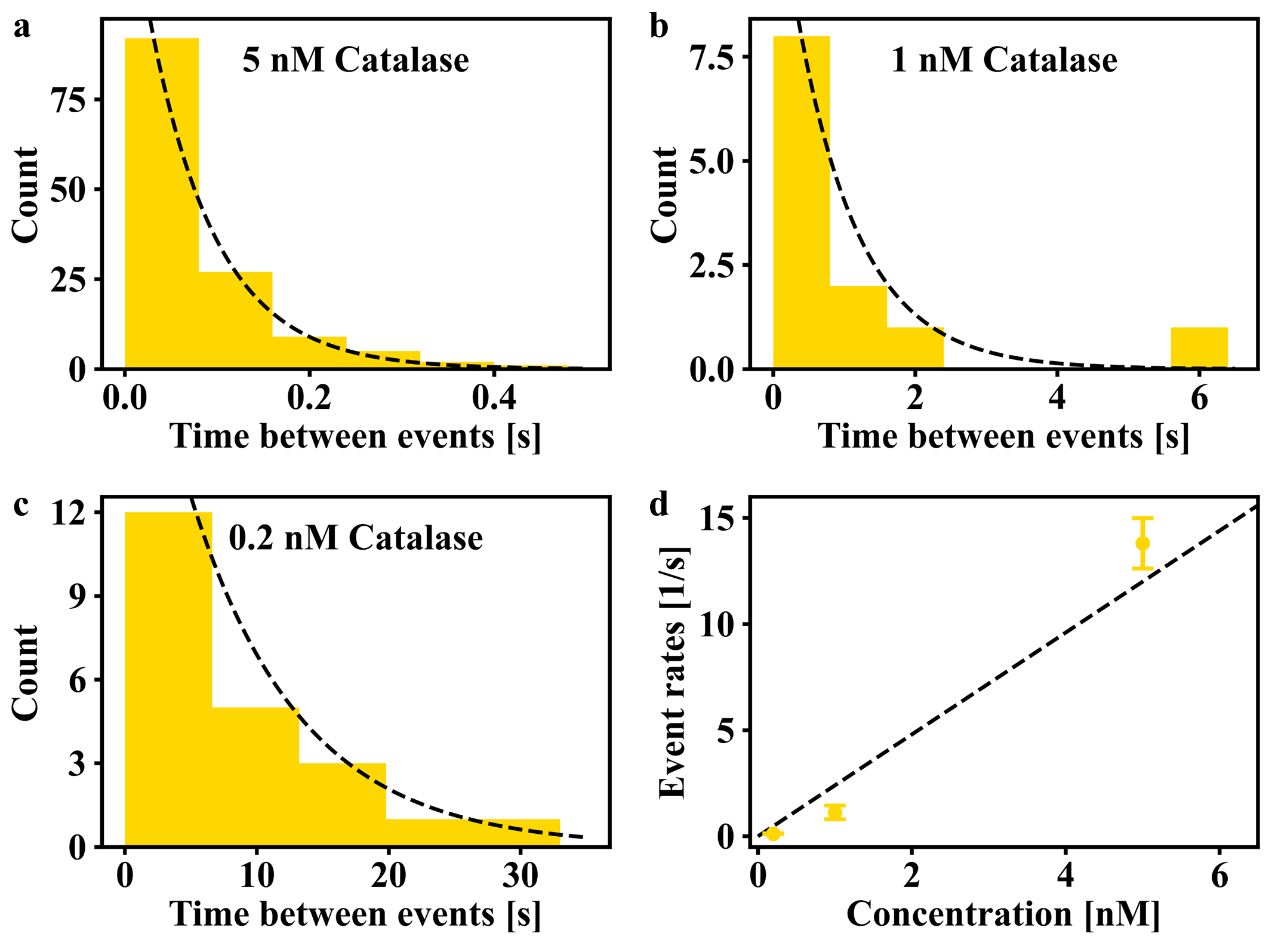}
    \caption{
    \textbf{Evidence for detection of single-protein events.}
    Time interval histograms at catalase concentrations of 5\,nM (a), 1\,nM (b), and 0.2\,nM (c), with the NaCl concentration maintained at approximately 7\,mM. 
    The black lines represent the fitting results using maximum log-likelihood estimation.
    (d)~Event rates versus catalase concentration, with the black dashed line representing a linear fit.
    }
    \label{fig:event rate}
\end{figure*}
We measure the time intervals between events at catalase concentrations of 5, 1, and 0.2\,nM (Fig.~\ref{fig:event rate}a-c) and estimate event rates of $\nu = \{14\pm 1\,\mathrm{s}^{-1}, 1.1\pm 0.3\,\mathrm{s}^{-1}, 0.12\pm 0.03\,\mathrm{s}^{-1}\}$, respectively. 
This shows a linear relationship between the event rate and catalase concentration (Fig.~\ref{fig:event rate}d).

\subsection{Entry features}
\label{sec:entry}

We next characterise the rising edge of the observed resonance shifts using two features. The rise height is the amplitude of the rising edge, and the rise time is the time it takes for the signal to reach half that amplitude. To determine these features, we fit each event with a sigmoid function~\cite{sigmoid} 
\begin{align}
\mathrm{Sigmoid}(t)={a_s \over 1+e^{-(t-t_0)/ b_s}} + c_s
\end{align}
where $a_s$, $b_s$, and $c_s$ are the fitting parameters, and $t_0$ is the centre time of the rising edge. The parameters $a_s$ and $2b_s$ correspond to the rise height and rise time, respectively.

Using Eq.~\eqref{eq:shift}, we estimate the excess polarisability of proteins from the rise heights.
Individual proteins experience slightly different electric field intensities upon entering the slot. We approximate the local intensity for each protein by the spatial average across the slot. %The resulting mean excess polarisabilities are close to their theoretical values (see main text).

\begin{figure*}[ht!]
    \centering
    \includegraphics[width=\textwidth]{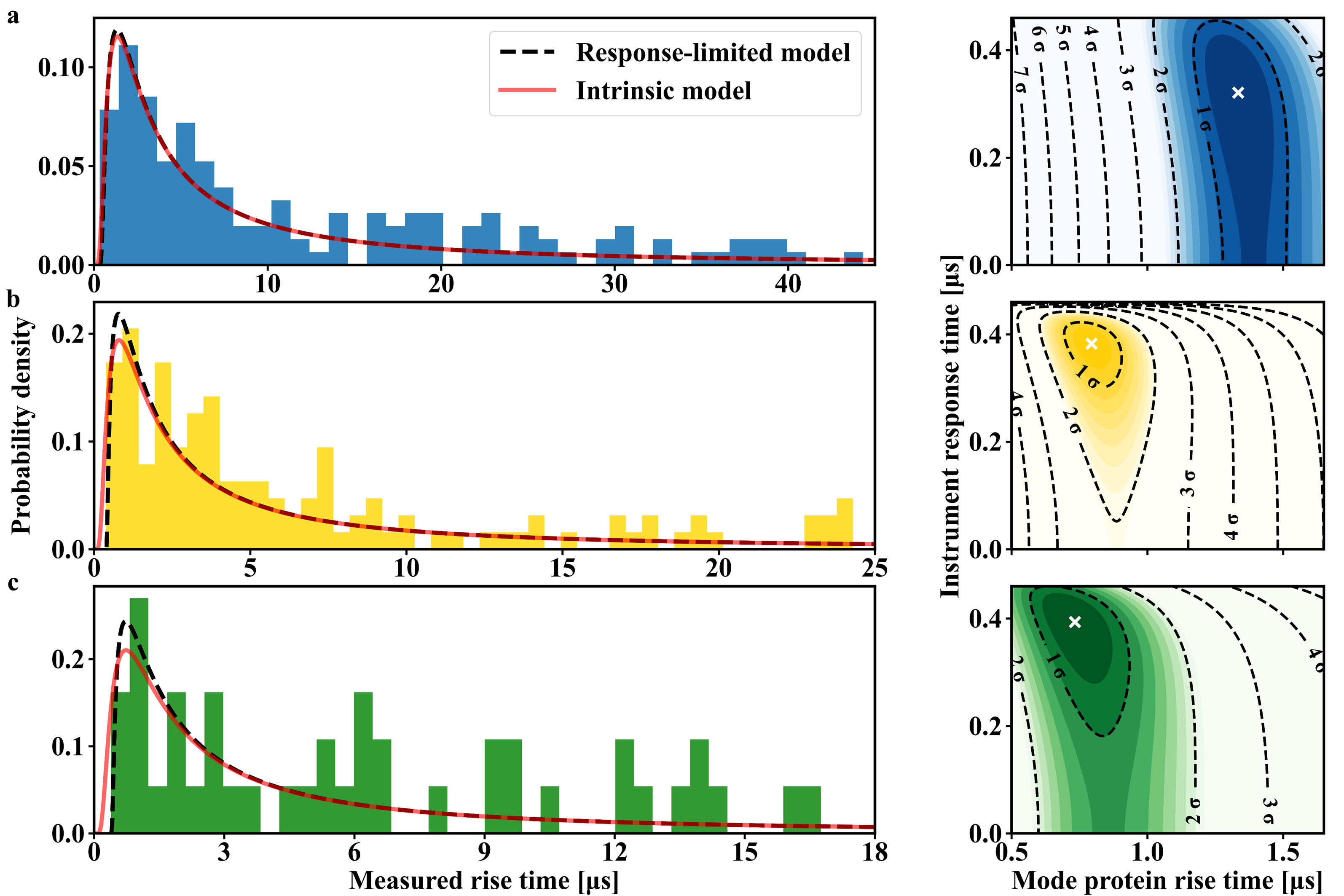}
    \caption{
    \textbf{Quantifying the diffusive motion of proteins.}
    Histogram of the measured rise times (left) for ferritin (a), catalase (b), and BSA (c).
    The black dashed lines and red lines show fits to the response-limited model and the intrinsic model, respectively.
    Two-dimensional log-likelihood maps obtained from the fits (right), showing the parameter space of the intrinsic rise time and effective time constant. 
    Each log-likelihood map is normalized to its maximum log-likelihood value. 
    The cross marks indicate the maximum log-likelihood estimates, and the contours represent confidence intervals, with each contour stepping out from the mode point in units of standard deviation.
    }
    \label{fig:risetimes}
\end{figure*}

The rise time $\tau_r$ reflects the timescale of protein diffusion into the optical mode and thus depends on the protein's diffusivity~\cite{nano}. Based on the Stokes-Einstein relation, the diffusivity for a spherical protein is given by
\begin{align}
D= {k_{\mathrm{B}} \mathcal{T} \over \gamma} = {k_{\mathrm{B}} \mathcal{T} \over 6\pi \eta r_h}
\end{align}
where $k_{\mathrm{B}}$ is Boltzmann's constant, $\mathcal{T}$ is the temperature (here 293~K), $\gamma$ is the drag coefficient, $\eta$ is the viscosity of the medium ($\eta_{D{}_2O}$=1.25 mPa$\cdot$s~\cite{d2oeta}), and $r_h$ is the hydrodynamic radius. 
The theoretical diffusivities are $D = \{ 27.0\,\mu \mathrm{m}^2/\mathrm{s}, 33.5\,\mu \mathrm{m}^2/\mathrm{s}, 49.3\,\mu \mathrm{m}^2/\mathrm{s}, 40.0\,\mu \mathrm{m}^2/\mathrm{s} \}$ for ferritin ($r_h$=6.35\,nm)~\cite{ferrR}, catalase (5.12\,nm)~\cite{cataR}, BSA (3.48\,nm)~\cite{cataR}, and dimeric BSA (4.3\,nm)~\cite{BSAR}, respectively.  
The value for ferritin is used regardless of the ferrihydrite core content, as the outer structural radius remains nearly identical~\cite{ferrR2}.

We describe the distribution of rise times using a first hitting time model~\cite{firstser}
\begin{align}
p_\mathrm{r}(\tau_\mathrm{r}) = \sqrt{3 \tau_p \over 2\pi \tau_\mathrm{r}^3}\exp \left({-{3 \tau_p \over 2 \tau_\mathrm{r}}}\right)
\end{align}
where $\tau_p = (x - x_0)^2 / (6D)$ is the mode protein rise time, defined as the mode of the distribution.
We plot this in the left panel of Fig.~\ref{fig:risetimes} (red curves).
We find that the intrinsic model fits the data less well as rise times become shorter, which is shown more clearly for smaller proteins (diffuse faster).
Measurement instruments, such as oscilloscopes, act as low-pass filters, causing the observed rise time to be longer than the actual rise time $\tau_o = \sqrt{\tau_\mathrm{r}^2 + \tau^2_\mathrm{res}}$, where $\tau_\mathrm{res}$ is the instrument response time. To account for this response, we introduce a response-limited model
\begin{align}
p_\mathrm{r}(\tau_o) = p_\mathrm{r}(\tau_\mathrm{r}){d\tau_\mathrm{r} \over d\tau_o} = \sqrt{3 \tau_p  \over 2\pi} {\tau_o \over (\tau_o^2 - \tau_\mathrm{res}^2)^{5 \over 4}} \exp \left({-{3 \tau_p \over 2 \sqrt{\tau_o^2 - \tau_\mathrm{res}^2}}} \right).
\end{align}
To estimate the protein rise time and the response time, we use the log-likelihood function
\begin{align}
l_{\tau}(\tau_p, \tau_\mathrm{res}) = \sum^N_{i=1} \ln p_\mathrm{r}(\tau_{o,i}) = \sum^N_{i=1} \Big(\ln \sqrt{3 \tau_p  \over 2\pi} \tau_{o,i} - {5 \over 4}\ln (\tau_{o,i}^2 - \tau_\mathrm{res}^2) -{3 \tau_p \over 2 \sqrt{\tau_{o,i}^2 - \tau_\mathrm{res}^2}} \Big).
\end{align}
We evaluate the log-likelihood over a range of values and take the values that maximise it as the parameter estimates (Fig.~\ref{fig:risetimes} \textit{right}).
The response-limited models for the three proteins agree well with the data, even at short rise times (black curves, Fig.~\ref{fig:risetimes} \textit{left}).
The fits to the ferritin, catalase, and BSA data yield mode protein rise times of 
$\tau_p = \{1300\pm 200\,\mu \mathrm{s}, 800\pm 100\,\mu \mathrm{s}, 700\pm 200\,\mu \mathrm{s}\}$ 
and instrument responses of $\tau_\mathrm{res} = \{300\pm200\,\mathrm{ns}, 380\pm60\,\mathrm{ns}, 400\pm100\,\mathrm{ns}\}$, respectively. The estimates mode protein rise times scale inversely with the diffusivity (Fig.~\ref{fig:features}b), as expected, and the instrument response times are consistent with the time constant of 320\,ns corresponding to our oscilloscope's 500\,kHz bandwidth.

\newpage
\subsection{Transit duration} 
\label{sec:duration}

We next characterise transit durations $T$ to estimate the observation window for protein motion.

\begin{figure*}[ht!]
    \centering
    \includegraphics[width=0.4\textwidth]{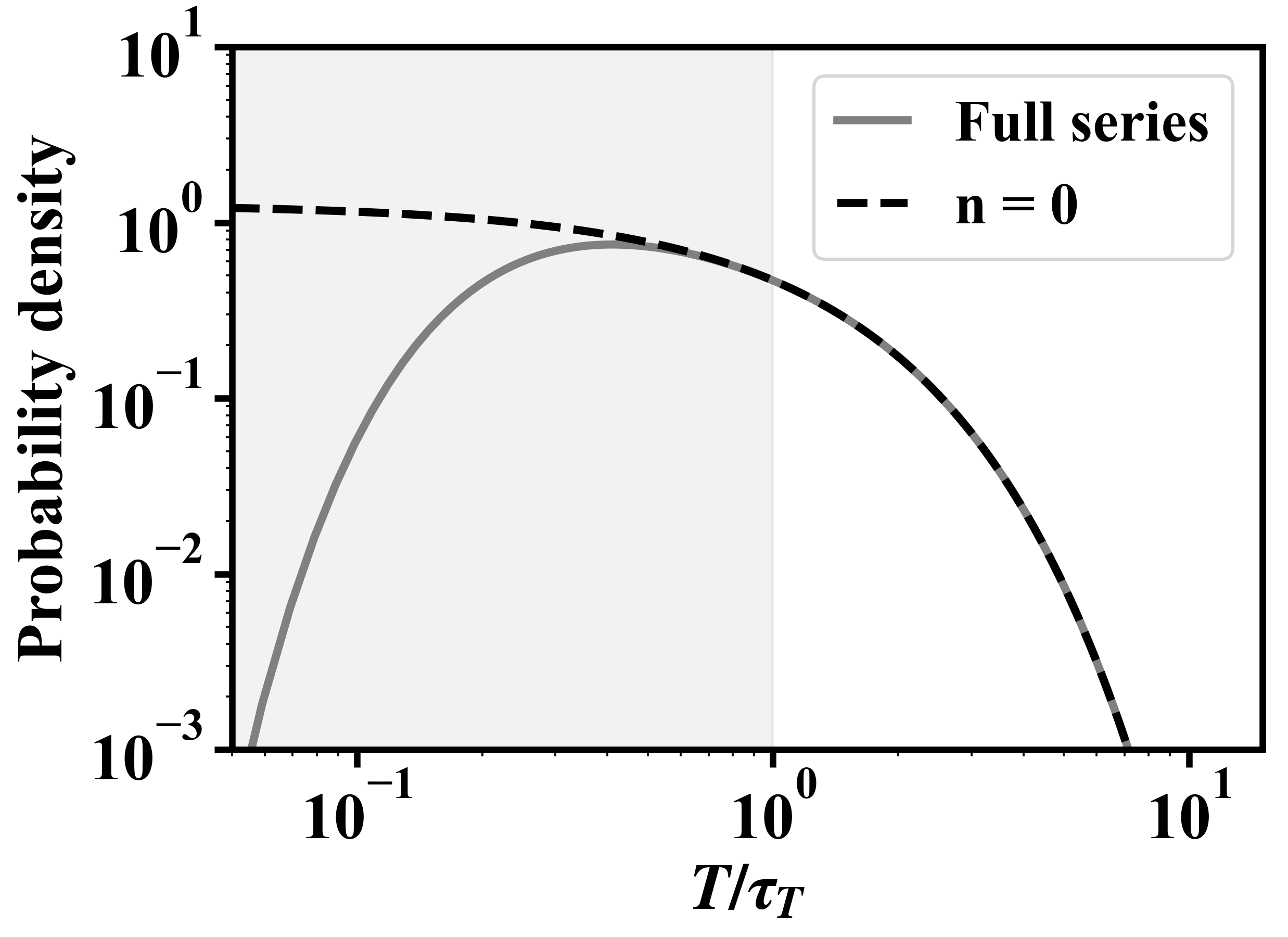}
    \caption{
    \textbf{Exponential approximation in the long time tail.}
    Comparison of the transit duration distributions obtained from the full series ($n=400$) and the lowest order mode ($n=0$). 
    The white area shows transit durations greater than the characteristic decay time, where both distributions exhibit approximately exponential decay.
    }
    \label{fig:dumodel}
\end{figure*}

\begin{figure*}[ht!]
    \centering
    \includegraphics[width=0.75\textwidth]{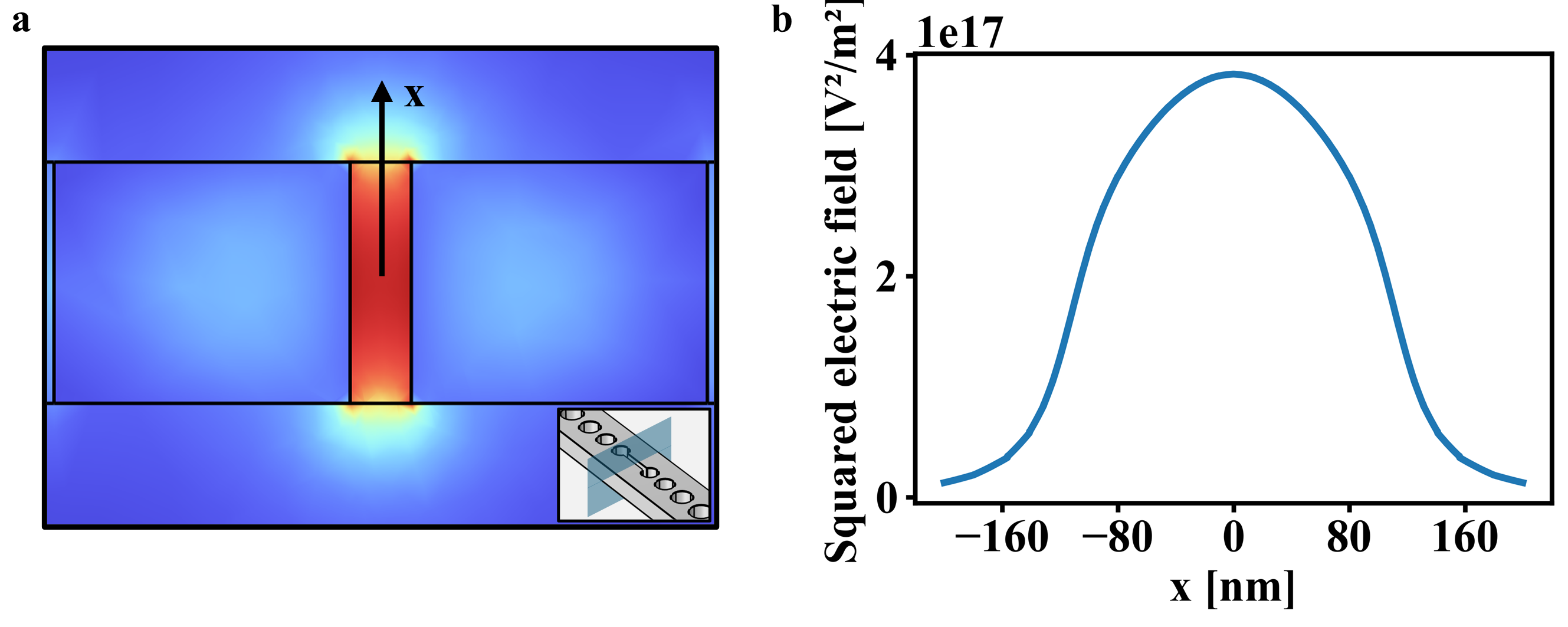}
    \caption{
    \textbf{Finite-element simulation of the electric field distribution inside the slot.}
    (a)~Electric field distribution across the slot (cross-section plane inset).
    (b)~Profile of the squared electric field along the $x$-axis.
    }
    \label{fig:simu}
\end{figure*}

The transit duration distributions can be described by a first escape time model~\cite{firstser}
\begin{align}
p_T(T) ={4 \pi D \over L^2} \sum^{\infty}_{n=0}  (2n+1) \sin {(2n+1) \pi x_0 \over L}\exp \left(-{(2n+1)^2 \over \tau_T}T \right)
\end{align}
where $L$ is the effective optical mode length and $\tau_T = L^2/(\pi^2 D)$ is the characteristic decay time of the lowest order mode. 
Proteins that escape before reaching the region of maximum optical field produce weaker shifts and short events, some of which may be missed. 
To reduce the influence of these missed events, we restrict the fit to the long time tail ($T>\tau_T$). 
In this regime, the duration distribution is dominated by the lower order mode ($n=0$) and is therefore approximately exponential $p_T(T) \propto e^{-T/\tau_T}$ (white area, Fig.~\ref{fig:dumodel}). As shown in Fig.~\ref{fig:simu}, our cavities produce an approximately quadratic potential with a length of $L \approx 320$\,nm. 
Using this length, we estimate the characteristic decay times of $\tau_T = \{ 0.38\,\mathrm{ms}, 0.31\,\mathrm{ms}, 0.26\,\mathrm{ms}, 0.21\,\mathrm{ms}\}$ for ferritin, catalase, dimeric BSA, and monomeric BSA, respectively.
We use their mean value of approximately 0.29\,ms as a common threshold above which the transit duration distributions are fitted. 

\begin{figure*}[ht!]
    \centering
    \includegraphics[width=\textwidth]{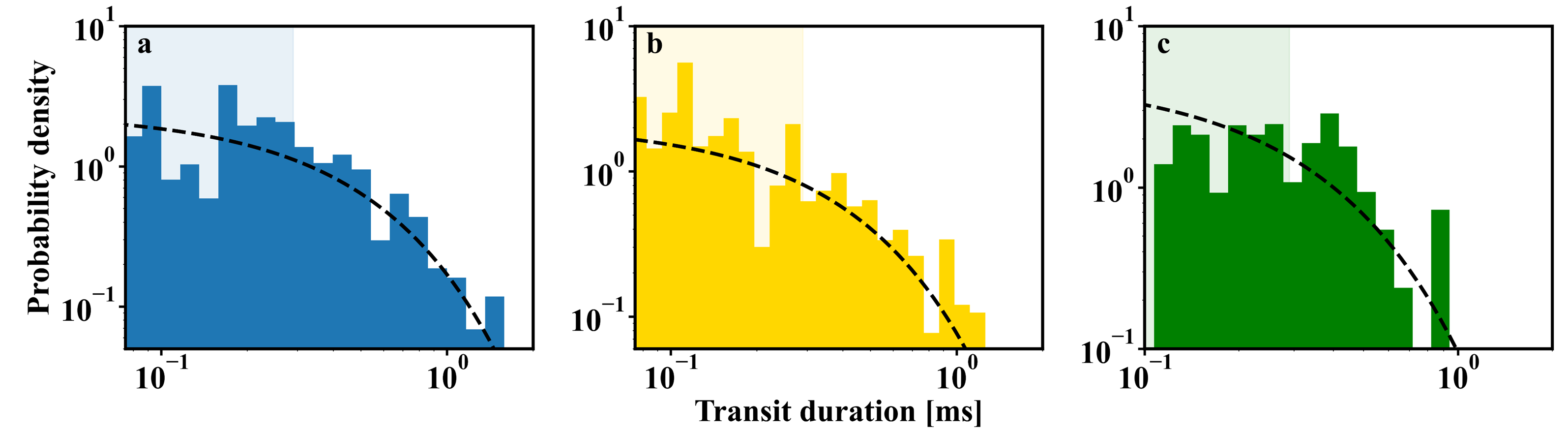}
    \caption{
    \textbf{Long protein transit durations.}
    Transit duration distributions for ferritin (a), catalase (b), and BSA (c). 
    The dashed lines show fits to the exponential model. 
    The white area indicates transit duration above the common threshold of 0.29\,ms.
    }
    \label{fig:durations}
\end{figure*}

\newpage
Figure~\ref{fig:durations} shows the transit duration distributions for the three proteins. All distributions typically span hundreds of microseconds and exhibit exponentially decaying tails.
The fits yield characteristic decay times of $\tau_T = \{0.38 \pm 0.06\,\mathrm{ms}, 0.30 \pm 0.06\,\mathrm{ms}, 0.25 \pm 0.09\,\mathrm{ms} \}$ for ferritin, catalase, and BSA, respectively. 

\clearpage
\newpage
\subsection{Full transit features}
\label{sec:fulltransit}

We now extend our analysis to full transit traces.

\subsubsection{Amplitude channels}

From Eq.~\eqref{eq:shift}, the wavelength shift in the small shift limit $|\delta \omega| \ll \omega_0$ is
\begin{align}
\delta \lambda(x) = a_\mathrm{m} I \alpha
\label{eq:lambda}
\end{align}
where $a_\mathrm{m} = \pi c/(\omega_0 V_\mathrm{m} \epsilon_m)$ and $c$ is the speed of light. If the proteins reach the position of maximum electric field intensity during the transits, their peak shifts approach the maximum shift $\delta \lambda_\mathrm{p} \approx \delta \lambda_\mathrm{max}$. 
Under this assumption, we estimate the excess polarisability for each transit event as $\alpha = \delta \lambda_\mathrm{p}/a_\mathrm{m}$. Although individual estimates exhibit considerable variability (see main text), the mean values agree well with the theoretical values (Fig.~\ref{fig:features}c).

We next evaluate the standard deviation of the wavelength shift $\sigma_\lambda$, as an alternative to the shift peak. From Eq.~\eqref{eq:lambda}, the shift standard deviation is given by
\begin{align}
\sigma_\lambda = a_\mathrm{m} \sqrt{\mathrm{Var}(I)} \alpha.
\end{align}
The deviation scales with both the spread of the mode intensity sampled by the protein and its excess polarisability. 
Since the optical potential is approximately quadratic (Fig.~\ref{fig:simu}), we approximate the normalised intensity profile as $I(x) = -4x^2/L^2 + 1$, which gives $\mathrm{Var}(I) = 16 \mathrm{Var}(x^2)/L^4$.
If proteins sample positions uniformly within the optical potential, then $\langle x^2\rangle_t =L^2/12$ and $\langle x^4\rangle_t =L^4/80$. This gives $\mathrm{Var}(x^2)= L^4/180$, so the shift standard deviation is
\begin{align}
\sigma_\lambda = {2 \over 3\sqrt{5}} a_\mathrm{m} \alpha.
\end{align}

\begin{figure*}[ht!]
    \centering
    \includegraphics[width=0.8\textwidth]{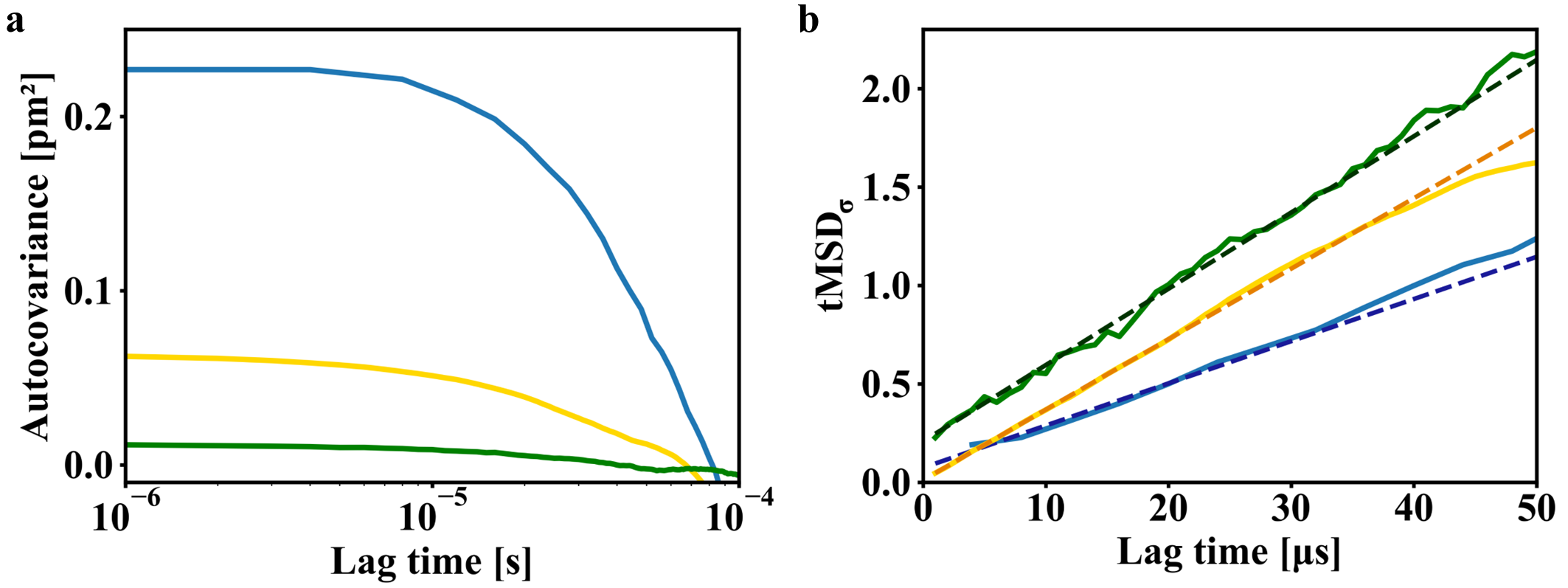}
    \caption{
    \textbf{Standard deviation (spread) based feature extraction.} 
    Typical curves of autocovariance (a) and time-averaged mean squared displacements (b) for the three proteins.
    The dashed lines represent linear fits.
    }
    \label{fig:twofeatures}
\end{figure*}

To determine the shift standard deviation, we use the unnormalised autocorrelation (autocovariance) function 
\begin{align}
C(\tau) &= {1 \over N-\tau} \sum^{N-\tau-1}_{t=0} (\delta \lambda (t)-\langle \delta \lambda \rangle)(\delta \lambda(t+\tau)-\langle \delta \lambda \rangle)
\end{align}
where $\tau$ is the lag time. 
At zero lag, the autocovariance equals the variance of the measured wavelength shift, which includes contributions from both the underlying signal and measurement noise.
If the measurement noise is white and uncorrelated with the signal, it contributes only at zero lag. For each protein, the autocovariance remains nearly constant from first nonzero lag time $\tau_\mathrm{min}$ up to approximately 10\,$\mu$s (Fig.~\ref{fig:twofeatures}a), suggesting negligible signal decorrelation over the first nonzero lag. To suppress the contribution of white noise, we therefore estimate the shift standard deviation as $\sigma_\lambda \approx \sqrt{C (\tau_\mathrm{min})}$. 

%We find that proteins with higher molecular weights typically exhibit larger autocovariance values at the shortest lag time (Fig.~\ref{fig:twofeatures}a). 

We find that the mean shift standard deviations scale well with the protein's excess polarisabilities (Fig.~\ref{fig:features}e), but for individual events, shift standard deviations and peak shifts yield comparably accurate estimates of excess polarisability.
We use simulation results to examine this comparison in more detail in Chapter~\ref{sec:sims}.

\subsubsection{Temporal channels}
\label{sec:tmsd}

To analyse the diffusive dynamics of the protein, we normalise the record by one of the two amplitude estimates and calculate its time-averaged mean square displacement (tMSD).
The peak-normalised record is $\Lambda(t) = \delta\lambda(t)/\delta\lambda_{\mathrm{p}}$, and both amplitude estimates follow from it.
Its maximum is the peak estimate, and its spread recovers the other, $\sigma_\lambda = \delta\lambda_{\mathrm{p}}\sqrt{\mathrm{Var}(\Lambda)}$.
Dividing instead by the spread gives $\Lambda_\sigma(t) = \delta\lambda(t)/\sigma_\lambda$, whose variance is unity and which leaves the peak free.
The tMSD of either record is
\begin{align}
\langle \Delta \Lambda^2 (\tau)\rangle_t &= {1 \over N-\tau} \sum^{N-\tau-1}_{t=0} (\Lambda(t+\tau) - \Lambda(t))^2.
\label{eq:tmsd-lambda}
\end{align}
Normalising by the peak makes the signal its own ruler: for a given mode profile the steepness depends on the level alone, $|\nabla\Lambda|^2 = f(\Lambda)$, so the initial slope of the tMSD is the diffusivity times a geometric weight,
\begin{align}
\partial_{\tau} \langle [\Delta \Lambda (\tau)]^2 \rangle_t |_{\tau \to 0} = 2 D \langle |\nabla \Lambda|^2\rangle.
\label{eq:tmsd-weight}
\end{align}
For each measured transit the diffusivity follows from the per-event slope under the coverage assumption already made for the shift standard deviation: a particle exploring the quadratic profile uniformly across the mode length $L$ visits $\Lambda = 1-4x^2/L^2$ with $\langle|\nabla\Lambda|^2\rangle = 16/(3L^2)$, and the initial slope of the peak-normalised tMSD becomes
\begin{align}
\partial_{\tau} (\mathrm{tMSD}_\mathrm{p}) |_{\tau \to 0} = {32 D \over 3 L^2} ,
\label{eq:tmsd-slope}
\end{align}
a linear relationship with the protein's diffusivity.
Similarly, since $\mathrm{Var}(\Lambda) = 4/45$, the initial slope of the standard-deviation-normalised tMSD is
\begin{align}
\partial_{\tau} (\mathrm{tMSD}_\sigma) |_{\tau \to 0} = {\partial_{\tau} (\mathrm{tMSD}_\mathrm{p}) |_{\tau \to 0} \over  \mathrm{Var}(\Lambda)} = {120 D \over L^2}.
\end{align}
Figure~\ref{fig:twofeatures}b shows examples of tMSDs for the three proteins. The fitted lines tend to be steeper for smaller proteins.

\subsubsection*{Appendix: the gradient weight}

The diffusion channel evaluates the tMSD of the record normalised by each amplitude estimate,
\begin{align}
\Lambda(t) = {\delta \lambda (t) \over \delta \lambda_\mathrm{p}}, \qquad \Lambda_\sigma (t) = {\delta \lambda (t) \over \sigma_\lambda}.
\label{eq:lambdas-si}
\end{align}
Each estimate is the initial slope of that tMSD, $\mathcal{S}$, divided by twice the record's gradient weight (Eq.~\eqref{eq:tmsd-weight}).
Since the shift is proportional to the mode intensity along the trajectory, each weight is the mode's own gradient weight divided by the square of its normalisation,
\begin{align}
G = {\langle |\nabla I|^2\rangle \over \tilde{I}_{\mathrm{p}}^2} , \qquad
G_\sigma = {\langle |\nabla I|^2\rangle \over \mathrm{Var}(I)} ,
\label{eq:weights-si}
\end{align}
with $\tilde I_{\mathrm p}$ the mode intensity at the position of the peak and $\mathrm{Var}(I)$ its variance over the positions the molecule samples. Finite records only approximate this uniform-sampling limit.
Under the assumptions $\tilde I_{\mathrm p} = 1$ and $\sigma_\lambda \propto \alpha\sqrt{\mathrm{Var}(I)}$, the two slopes differ by $(\delta\lambda_{\mathrm p}/\sigma_\lambda)^2 = \tilde I_{\mathrm p}^2/\mathrm{Var}(I)$, which is exactly the ratio $G_\sigma/G$ of the two weights.
The estimate $D = \mathcal{S}/(2G) = \mathcal{S}_\sigma/(2G_\sigma)$ is therefore the same either way, and the two routes differ in practice only through the error in their amplitude.

\subsection{Dimeric BSA}
\label{sec:dimer}

\begin{figure*}[ht!]
    \centering
    \includegraphics[width=0.91\textwidth]{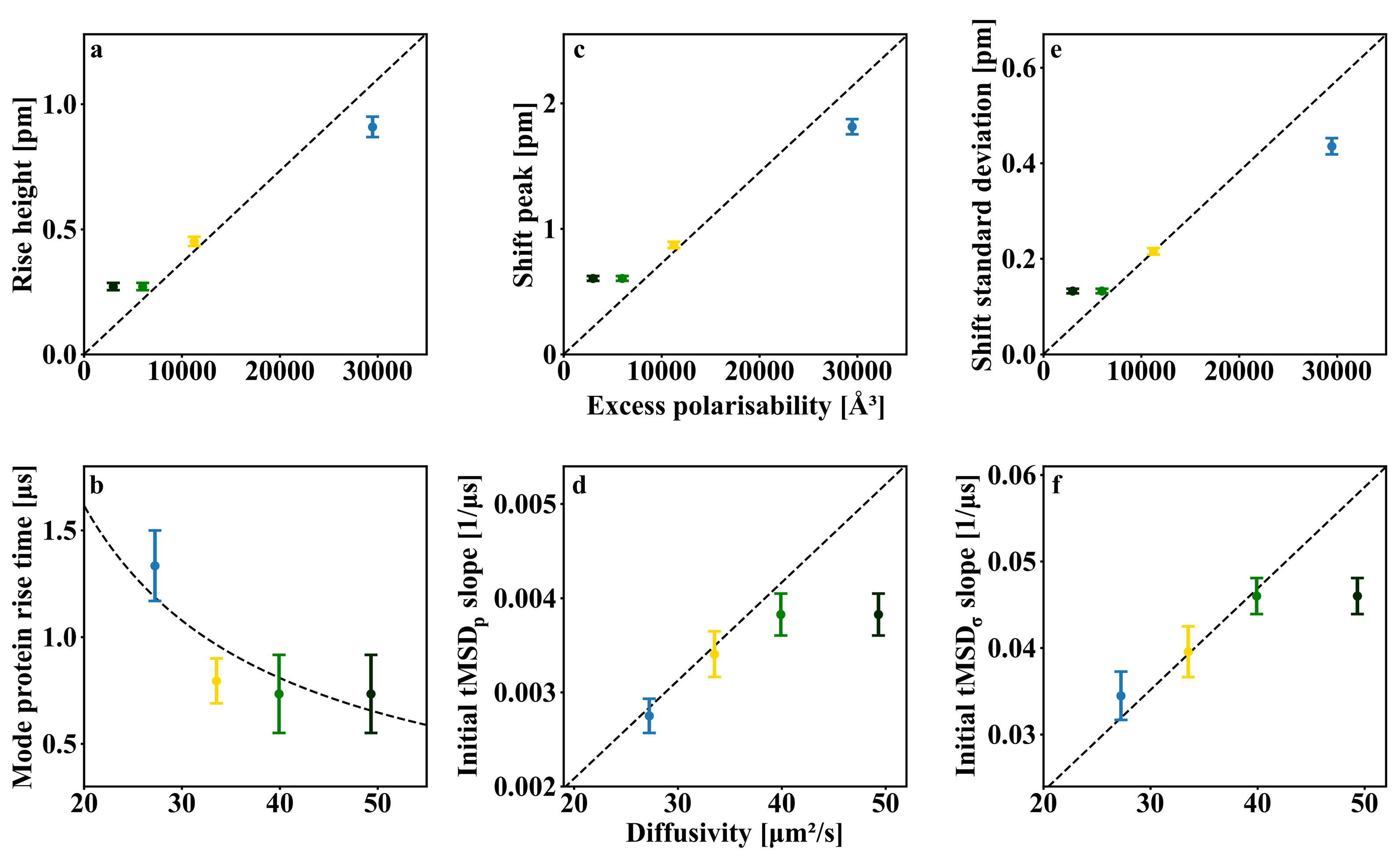}
    \caption{
    \textbf{Evidence for dimeric BSA from six features.} 
    Each panel pair shows one amplitude and one temporal feature.
    (a,b)~Rising edge: rise height and mode protein rise time.
    (c,d)~Peak: shift peak and initial tMSD$_\mathrm{p}$ slope.
    (e,f)~Spread: shift standard deviation and initial tMSD$_\sigma$ slope.
    The black dashed lines represent the corresponding theoretical predictions and fits.
    The darkgreen points show the analysis assuming BSA is monomeric.
    For the full transit features shown in (c-f), only events with durations at least 100\,$\mu$s are used to exclude contributions from proteins that leave the slot before fully entering the optical mode.
    }
    \label{fig:features}
\end{figure*} 

We find that all features show better agreement with dimeric BSA instead of BSA (Fig.~\ref{fig:features}).
Given the noise level of our measurements (90\,kDa, see Section~\ref{sec:shift}), monomeric BSA (66\,kDa) is difficult to detect reliably. 
From mass photometry measurements, we find that approximately 20$\%$ of BSA in the solution exists as dimers (Section~\ref{sec:mass}). 
We therefore attribute most of the observed BSA events to dimeric BSA (132\,kDa). 

\clearpage
\newpage
\section{Single-transit protein classification}
\label{sec:classify}

In the previous section, we obtained two sets of amplitude and temporal features from transit events, one based on the peak shift and the other on the standard deviation of the shift. We now use these features to classify individual proteins.

\subsection{Classification algorithms}

We first compare the classification performance of several machine learning algorithms using the peak-based features: the shift peak and the initial slope of the peak-normalised tMSD.

\label{sec:classalgos}

\begin{figure*}[ht!]
    \centering
    \includegraphics[width=\textwidth]{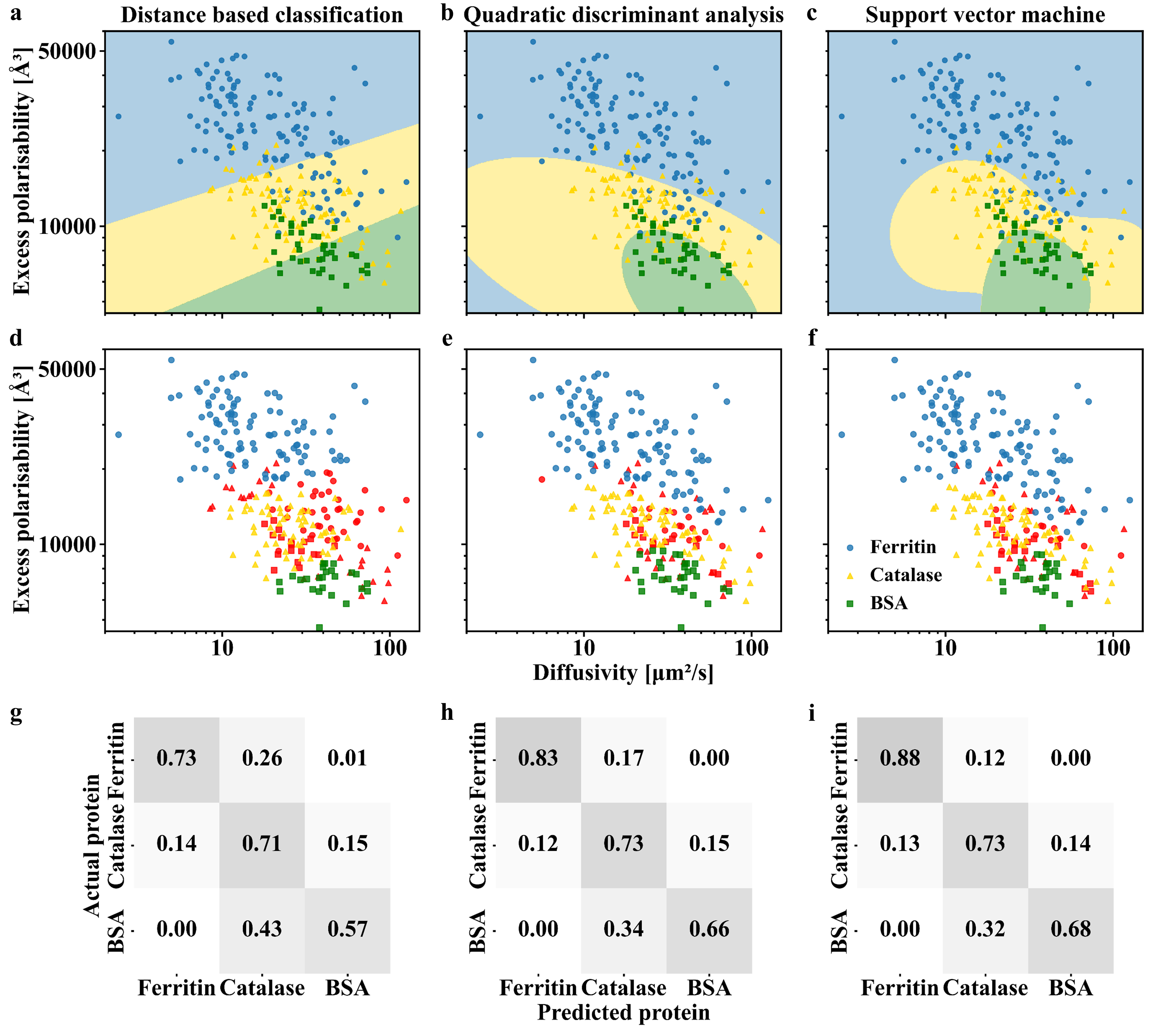}
    \caption{
    \textbf{Visualization of protein classification results based on machine learning algorithms.}
    Distance based classification, quadratic discriminant analysis, and a support vector machine are used.
    (a-c) Decision regions of the three classifiers in the peak-based feature space.
    (d-f) Classification results for individual transit events, with misclassified events highlighted in red.
    (g-i) The corresponding confusion matrices.
    }
    \label{fig:histerror}
\end{figure*} 

\subsubsection{Distance based classification}

We initially classify each protein using distance based classification, which assigns each event to the class with the closest reference point in the feature space. Each reference point is determined by the corresponding protein's theoretical excess polarisability and diffusivity.
As shown in Fig.~\ref{fig:histerror}a, this algorithm forms linear decision boundaries based on the Euclidean distance to each reference point. 
However, the protein classes are not clearly separable by linear boundaries, resulting in many misclassified events (Fig.~\ref{fig:histerror}d). 
The classification accuracies are 73$\%$, 71$\%$, and 57$\%$ for ferritin, catalase, and BSA, respectively (Fig.~\ref{fig:histerror}g).

\subsubsection{Quadratic discriminant analysis}

To obtain nonlinear decision boundaries, we utilize quadratic discriminant analysis, which assigns each event to the protein class with the highest probability based on the multivariate Gaussian distribution of each class. 
For a $d$-dimensional feature vector $\vec{q}$, the probability density function of a multivariate Gaussian distribution is given by
\begin{align}
p_g(\vec{q}) &= {1 \over (2\pi)^{d/2} |\boldsymbol{\Sigma}|^{1/2} } e^{-{1 \over 2}(\vec{q}-\vec{\mu})^T \boldsymbol{\Sigma}^{-1} (\vec{q}-\vec{\mu})}
\end{align}
where $\vec{\mu}$ and $\boldsymbol{\Sigma}$ are the mean vector and covariance matrix of the feature vector $\vec{q}$, respectively. 
Because of its quadratic decision boundaries (Fig.~\ref{fig:histerror}b), this method reduces the number of misclassified events compared with distance based classification (Fig.~\ref{fig:histerror}e). 
To evaluate the classification performance and avoid overfitting, we employ 5-fold cross-validation.
The dataset is divided into five equally sized folds. 
In each iteration, the model is trained on four folds and tested on the remaining fold. 
This procedure is repeated five times across all folds so that every event is evaluated only by a model that has not seen it. 
The final accuracy is obtained by averaging the accuracies across the five folds. 
As shown in Fig.~\ref{fig:histerror}h, the classification accuracies are 83$\%$, 73$\%$, and 66$\%$ for ferritin, catalase, and BSA, respectively. 

\subsubsection{Support vector machine}

We next classify each protein using a support vector machine, another method capable of finding nonlinear decision boundaries.
The support vector machine determines the Lagrange multipliers $\zeta_i$ by solving the following dual optimization problem
\begin{align}
&\max_{\zeta} \Big( \sum_i \zeta_i -{1 \over 2} \sum_{i=1} \sum_{j=1} \zeta_i \zeta_j y_i y_j K_r(q_i, q_j) \Big)
\end{align}
where $y_i$ is the class label and $K_r$ is the kernel function. We use a radial basis function kernel $K_r(q, q_i) = e^{-\gamma_k \|q-q_i\|^2}$, where $\gamma_k$ is kernel coefficient. 
Using the optimized Lagrange multipliers, we assign each transit event to a class based on the decision function 
\begin{align}
f(q) = \sum_i \zeta_i y_i K_r(q, q_i) + b
\end{align}
where $b = y_s - \sum_i \zeta_i y_iK_r(q_i,q_s)$ is the bias term calculated from a margin support vector $q_s$ satisfying $0 < \zeta_s < c_p$, and $c_p$ is the penalty parameter. 

\begin{table}[h!]
    \centering
    \setlength{\tabcolsep}{10pt}
    \begin{tabular}{c|ccccc}
    $c_p$ & $\gamma_k=0.05$ & $\gamma_k=0.1$ & $\gamma_k=0.5$ & $\gamma_k=1$ & $\gamma_k=5$ \\
    \hline
    0.1 & $0.58 \pm 0.04$ & $0.67 \pm 0.03$ & $0.72 \pm 0.04$ & $0.73 \pm 0.05$ & $0.59 \pm 0.02$ \\
    0.5 & $0.69 \pm 0.04$ & $0.71 \pm 0.05$ & $0.79 \pm 0.05$ & $0.79 \pm 0.05$ & $0.75 \pm 0.04$ \\
    1   & $0.71 \pm 0.05$ & $0.74 \pm 0.08$ & $0.79 \pm 0.04$ & $0.79 \pm 0.05$ & $0.76 \pm 0.05$ \\
    5   & $0.77 \pm 0.05$ & $0.78 \pm 0.04$ & $\mathbf{0.80 \pm 0.06}$ & $0.77 \pm 0.05$ & $0.71 \pm 0.07$ \\
    10  & $0.77 \pm 0.04$ & $0.79 \pm 0.04$ & $0.79 \pm 0.06$ & $0.76 \pm 0.05$ & $0.70 \pm 0.07$
    \end{tabular}
    \caption{
    \textbf{Grid search over $c_p$ and $\gamma_k$ using 5-fold cross-validation using peak-based features.}
    A $5\times5$ grid is evaluated over
    $c_p \in \{0.1, 0.5, 1, 5, 10\}$ and
    $\gamma_k \in \{0.05, 0.1, 0.5, 1, 5\}$.
    Each value represents the mean classification accuracy and its standard deviation
    across the five folds.
    The best-performing parameter combination
    ($c_p=5$, $\gamma_k=0.5$) is shown in bold.
    }
    \label{table:cv}
\end{table}

To determine values for $c_p$ and $\gamma_k$, we perform a grid search over the $(c_p,\,\gamma_k)$. 
As shown in Table~\ref{table:cv}, the combination $c_p=5$ and $\gamma_k=0.5$ yields the highest mean accuracy in 5-fold cross-validation ($80\pm 6\%$), where the uncertainty represents the standard deviation across five folds. 
Compared with quadratic discriminant analysis, the support vector machine produces more flexible nonlinear decision boundaries (Fig.~\ref{fig:histerror}c) and achieves higher accuracy overall, with accuracies of 88$\%$, 73$\%$, and 68$\%$ for ferritin, catalase, and BSA, respectively (Fig.~\ref{fig:histerror}i). 

\subsection{Adding spread-based features}

\begin{figure*}[ht!]
    \centering
    \includegraphics[width=\textwidth]{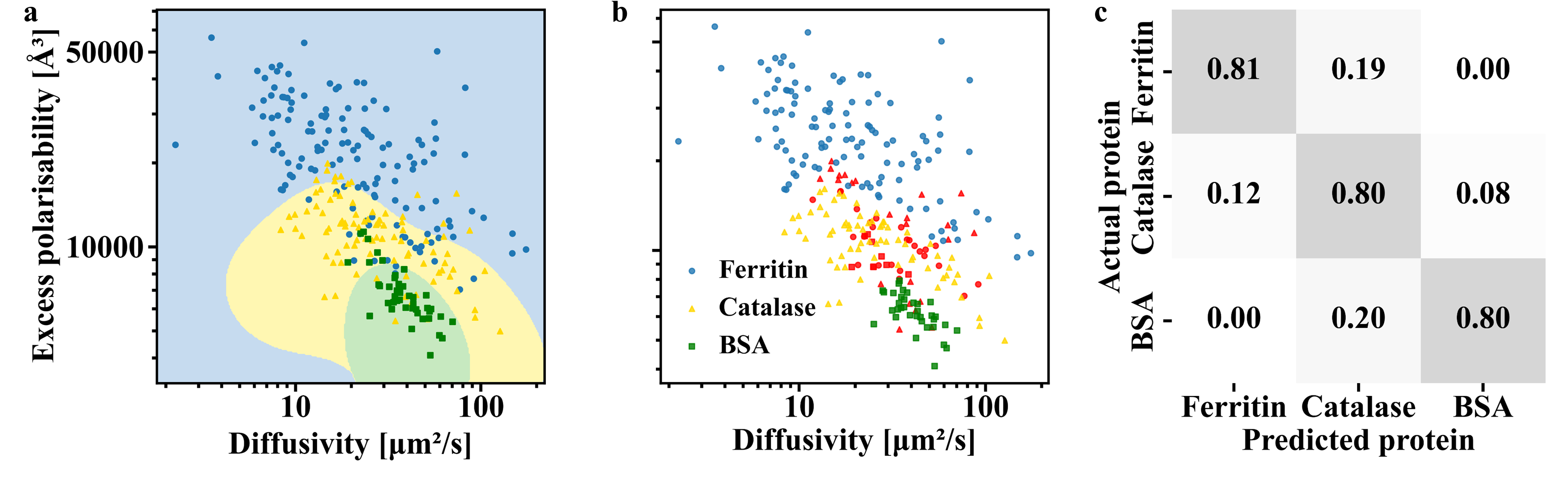}
    \caption{
    \textbf{Classification performance using spread-based features.} 
    (a)~Decision regions of the support vector machine in the feature space.
    (b)~Classification results for individual transit events, with misclassified events highlighted in red.
    (c)~The corresponding confusion matrices.
    }
    \label{fig:sigmaclass}
\end{figure*} 

\begin{table}[h!]
    \centering
    \setlength{\tabcolsep}{10pt}
    \begin{tabular}{c|ccccc}
        $c_p$ & $\gamma_k=0.05$ & $\gamma_k=0.1$ & $\gamma_k=0.5$ & $\gamma_k=1$ & $\gamma_k=5$ \\
        \hline
        0.1 & $0.51 \pm 0.01$ & $0.58 \pm 0.02$ & $0.71 \pm 0.04$ & $0.74 \pm 0.03$ & $0.62 \pm 0.02$ \\
        0.5 & $0.68 \pm 0.03$ & $0.74 \pm 0.06$ & $0.79 \pm 0.05$ & $0.80 \pm 0.04$ & $0.77 \pm 0.06$ \\
        1   & $0.74 \pm 0.06$ & $0.78 \pm 0.06$ & $\mathbf{0.80 \pm 0.04}$ & $0.79 \pm 0.03$ & $0.77 \pm 0.05$ \\
        5   & $0.77 \pm 0.06$ & $0.78 \pm 0.05$ & $0.79 \pm 0.03$ & $0.78 \pm 0.02$ & $0.75 \pm 0.05$ \\
        10  & $0.77 \pm 0.06$ & $0.78 \pm 0.05$ & $0.79 \pm 0.03$ & $0.78 \pm 0.04$ & $0.73 \pm 0.05$ \\
    \end{tabular}
    \caption{
    \textbf{Grid search over $c_p$ and $\gamma_k$ using 5-fold cross-validation using spread-based features.}
    A $5\times5$ grid is evaluated over
    $c_p \in \{0.1, 0.5, 1, 5, 10\}$ and
    $\gamma_k \in \{0.05, 0.1, 0.5, 1, 5\}$.
    Each value represents the mean classification accuracy and its standard deviation
    across the five folds.
    The best-performing parameter combination
    ($c_p=1$, $\gamma_k=0.5$) is shown in bold.
    }
    \label{table:cv2}
\end{table}

We next evaluate the classification accuracy of the support vector machine using spread-based features: the shift standard deviation and the initial slope of the standard-deviation-normalised tMSD. Figure~\ref{fig:sigmaclass} shows the resulting decision boundary, misclassification distribution, and the confusion matrix.
As in the previous section, we determine $c_p$ and $\gamma_k$ from the highest 5-fold cross-validation accuracy (Table~\ref{table:cv2}). The mean classification accuracy is $80 \pm 4\%$, comparable to that obtained using the peak-based features.

\begin{figure*}[ht!]
    \centering
    \includegraphics[width=0.7\textwidth]{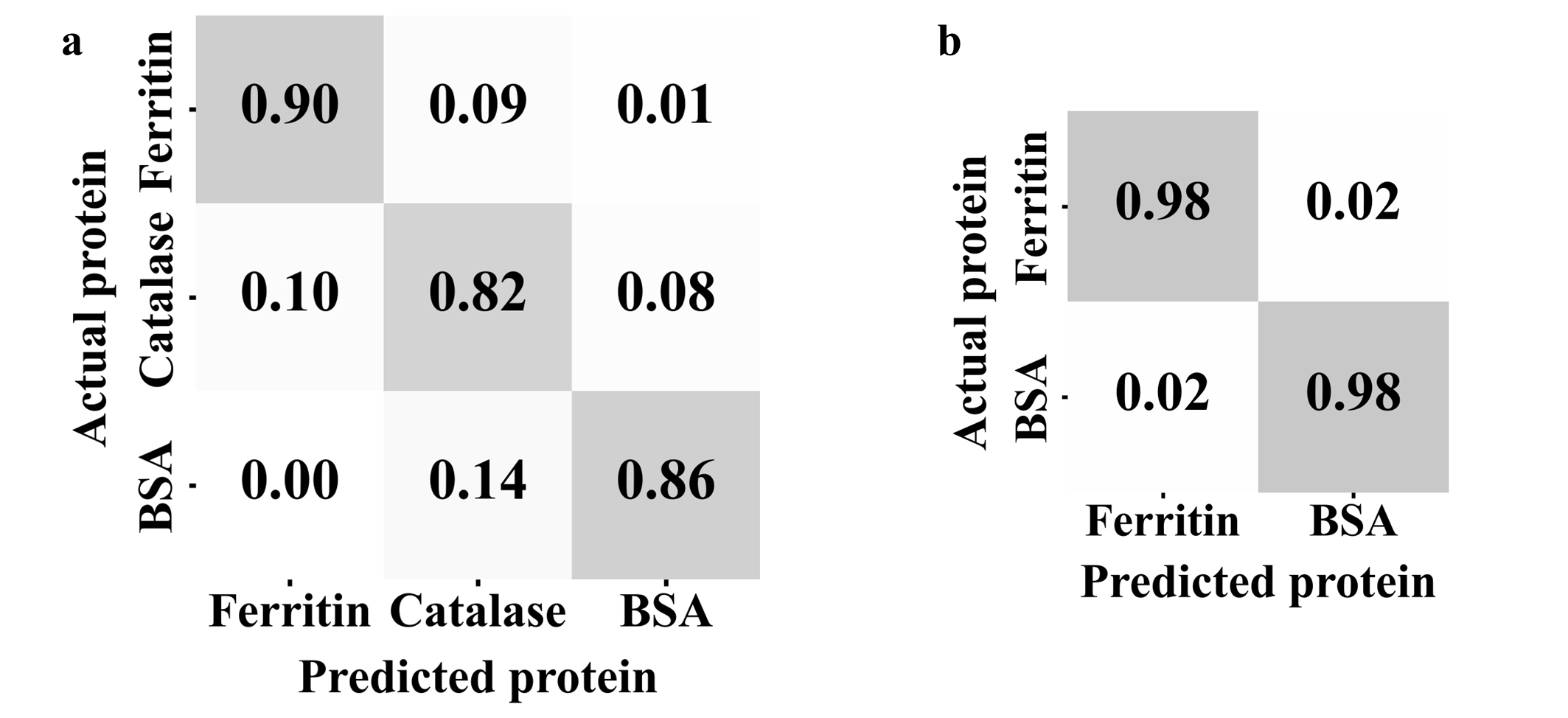}
    \caption{
    \textbf{Protein classification with combined peak and spread features.}
    (a)~Confusion matrix for classification of all three proteins.
    (b)~Confusion matrix for binary classification of ferritin and BSA.
    }
    \label{fig:bestclass}
\end{figure*} 

We therefore combine peak- and spread-based features for classification. As before, we use a support vector machine and determine its parameters through a grid search with 5-fold cross-validation.
As shown in Fig.~\ref{fig:bestclass}a, the class-specific accuracies increase to 90$\%$ for ferritin, 82$\%$ for catalase, and 86$\%$ for BSA. The overall classification accuracy averaged across the five folds is $87 \pm 5\%$.
This improvement suggests that although both approaches estimate the same physical quantities, their estimates provide complementary information for protein classification.
Most classification errors occur between proteins that differ in radius by $\sim$1\,nm (ferritin and catalase, or catalase and BSA). For the binary classification of ferritin and BSA, we achieve an accuracy of 98$\%$ (Fig.~\ref{fig:bestclass}b).

\clearpage
\section{Diffusion simulations}
\label{sec:sims}

We employ diffusion simulations to quantify the analysis features of Section~\ref{sec:1} independently of the experiment, and to project device performance to regimes the present transits do not reach, such as higher signal-to-noise ratio (SNR) or longer durations.

\subsection{Records and noise}
\label{sec:records}

\begin{figure*}[ht!]
    \centering
    \includegraphics[width=0.9\textwidth]{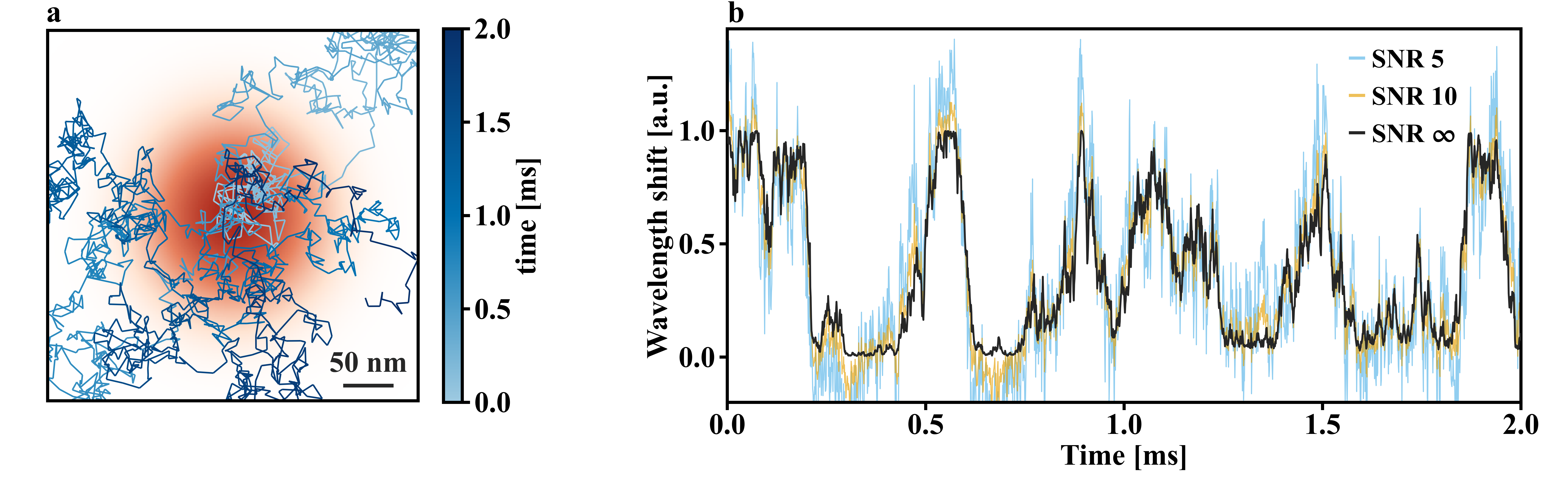}
    \caption{
    \textbf{Molecule diffusion simulation.}
    (a)~The molecular diffusion simulation within a fixed square chamber.
    (b)~The trace resultant from (a), in arbitrary units, with and without simulated noise profiles to match the experimental profiles at various SNR levels.
    }
    \label{fig:simmethod}
\end{figure*}

We take the molecule to be a point particle and simulate its two-dimensional diffusion by the Euler-Maruyama scheme with a fixed time step of 1\,$\mu$s, matching the experimental sampling. 
To set the transit duration, we confine the walk inside a 400\,nm square chamber with reflecting walls, and discard the first 10\,ms of each trajectory to reduce the impact of the artificial initial region (all simulations begin at the centre of the chamber).
The position is converted to a signal trace using a Gaussian fit to the measured optical mode profile, with an intensity width of $\ell \approx 80$\,nm for our cavities, and the experiment's $1/f$ noise profile is then added at controlled levels (Fig.~\ref{fig:simmethod}).
Event-free records made by the same recipe supply the baseline standard deviation $\sigma_\mathrm{n}$, measured over the same acquisition band as in the experiments. We define $\mathrm{SNR}=\delta\lambda_{\max}/\sigma_\mathrm{n}$, where $\delta\lambda_{\max}$ is the maximum possible noise-free shift, attained at the mode maximum.
The estimators of Section~\ref{sec:1} run over windows of 0.1\,ms to 1\,s from these continuous traces, at seven noise levels plus a noiseless limit and four diffusivities spanning 27 to 60\,$\mu$m$^2$/s.
We run twenty independent trajectories at each condition and in the following analysis compare against the known parameter set.

\subsection{The chamber response}
\label{sec:chamber}

The simulation confines the molecule to a reflecting box so that records can be made as long as we like (Section~\ref{sec:records}).
The estimator therefore does not see a transit through the mode, but the stationary fluctuation of a box of side $W = 400$\,nm.
That fluctuation is a sum of the box's standing modes, each excited in proportion to its overlap with the mode and decaying at $D(n\pi/W)^2$.

Because these modes decay at different rates, the tMSD has already begun to flatten over the lag range from which its slope is read, and the slope understates the diffusivity.
The noiseless traces let us measure by how much: the estimator returns 2.8, 3.5, 4.1 and 6.0 per cent less than the input $D$ at the four diffusivities.

The deficit is set by the geometry and is the same at every duration, so below we quote the diffusion errors against this measured value rather than against the input $D$.
The amplitude features need no correction, since they do not depend on how the record evolves in time.

\subsection{Bias and precision}
\label{sec:budget}

\begin{figure*}[ht!]
    \centering
    \includegraphics[width=\textwidth]{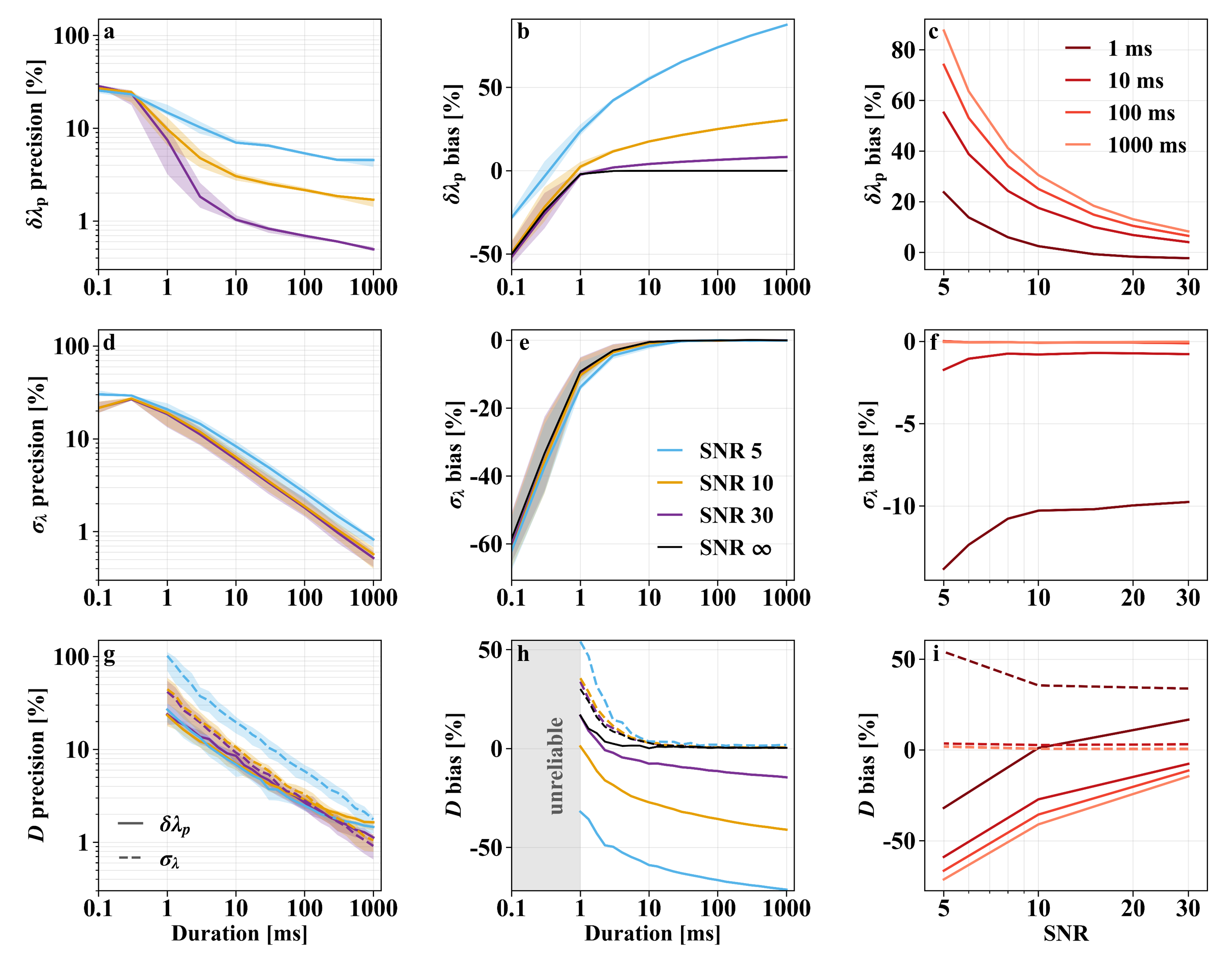}
    \caption{
    \textbf{Simulated bias and precision of the three features.}
    How the three features behave as the noise level and the observation duration change.
    (a-c)~The shift peak, $\delta\lambda_{\mathrm{p}}$; (d-f)~the shift standard deviation, $\sigma_\lambda$; (g-i)~the diffusivity, $D$, drawn twice: solid when the record is normalised by its peak, dashed when by its noise-subtracted standard deviation.
    Columns are precision against duration, bias against duration, and bias against noise.
    Bias is the distance of the typical value from ground truth.
    Precision is the spread of the estimates about their median.
    Ribbons span across diffusivities.
    }
    \label{fig:simbudget}
\end{figure*}

We analyse the quantitative performance of each feature through its precision and its bias.
Precision is the width of the scatter of repeated estimates, and we track how quickly it narrows as the record lengthens.
Bias is the offset of the typical estimate from the expected value of Section~\ref{sec:chamber}, and we track whether it persists as the noise and the duration change.
We combine them approximately in quadrature to obtain the total error.
Figure~\ref{fig:simbudget} shows precision and bias across the noise and duration axes, one row per feature.

First we analyse the amplitude features.
Both precisions tighten as the record lengthens (Fig.~\ref{fig:simbudget}a,d), but the peak only until the window first contains the mode maximum: past that the noise inflates the peak and widens its scatter, whereas the precision of the spread estimate keeps improving as mode sampling improves.
The spread becomes more precise than the peak once the record samples the mode evenly, at a crossover that shortens as the noise rises.
Their biases follow the same two causes (Fig.~\ref{fig:simbudget}b,c,e): the peak under-reads a short window and over-reads a noisy long one, crossing zero in between, while the spread keeps only the short-window deficit.
That deficit is larger and slower to close: sixty per cent low at 0.1\,ms, where the peak is within two per cent, and closed by 10\,ms.
Its noise variance is subtracted rather than maximised, so it carries no noise term (Fig.~\ref{fig:simbudget}f).

Figure~\ref{fig:simbudget}g-i shows the diffusivity estimated from the peak-normalised record (solid) and the spread-normalised record (dashed).
The two estimates differ because of errors in the normalisers.
With the chamber response absorbed into the expected value of Section~\ref{sec:chamber}, both return $D_{\mathrm{est}} = D(A_{\mathrm{true}}/A)^2$, where $A$ is the measured normaliser and $A_{\mathrm{true}}$ the ideal value assumed in its gradient weight (Eq.~\eqref{eq:weights-si}).
To first order, an error in $A$ therefore produces twice that error in $D$, with the opposite sign.
The peak is too small on a short record and too large on a noisy long record, so $D$ is first overestimated and then underestimated (Fig.~\ref{fig:simbudget}h,i).
Although its precision improves with duration (Fig.~\ref{fig:simbudget}g), the remaining bias keeps its total error above one per cent.
The spread normaliser's bias shows no noise term (Fig.~\ref{fig:simbudget}i), leaving only the short-record overestimate: tens of per cent at 1\,ms, a few per cent by 10\,ms, and below two per cent at 1\,s, at every noise level (Fig.~\ref{fig:simbudget}h).
In an experimental record, slow changes in the noise could also limit how accurately its variance is subtracted.
For both $\sigma_\lambda$ and spread-normalised $D$, the total error scales approximately as $T^{-1/2}$ between 10\,ms and 1\,s, including in the noiseless limit.

\subsection{Motional bandwidth}
\label{sec:bandwidth}

Diffusion has no timescale of its own, but the mode supplies one, the time a molecule takes to diffuse across the mode width $\ell$
\begin{align}
\tau_w = {\ell^2 \over D} 
\label{eq:tauw-si}
\end{align}
which is $160\,\mu$s at 40\,$\mu$m$^2$/s for $\ell \approx 80$\,nm.
A displacement $d$ along the mode changes the record by a fraction of order $d/\ell$.
Motion that shifts the signal by as much as the noise therefore spans $d \sim \ell/\mathrm{SNR}$, and the diffusion time over that displacement is
\begin{align}
\delta\tau \sim {\tau_w \over 2\,\mathrm{SNR}^2} .
\label{eq:deltatau-si}
\end{align}
Averaging over a record recovers motion weaker than this, so $\delta\tau$ is a scale rather than a cutoff.
A record of duration $T$ resolves frequencies down to $1/T$.
The mode sets a knee near $1/\tau_w$ and the noise a fast scale $1/\delta\tau$, so the range of motion the record resolves is
\begin{align}
{T \over \delta\tau} \sim 2\,\mathrm{SNR}^2\,{T \over \tau_w} .
\label{eq:band-span-si}
\end{align}
This range grows with the duration and with the square of the SNR, both of which Section~\ref{sec:budget} already sweeps, so bandwidth adds no independent axis to that comparison.
It also supplies the dimensionless duration $T/\tau_w$ for comparing across geometries and diffusivities. At the reference diffusivity, the median experimental transit has $T/\tau_w\approx1.9$, whereas a one-second record has $T/\tau_w\approx6.25\times10^3$.
For a given protein at fixed wavelength and medium the SNR scales as $1/(V_\mathrm{m} \sigma_\mathrm{n})$, with $\sigma_\mathrm{n}$ the noise over the same acquisition band, so the engineering handles are $V_\mathrm{m} \sigma_\mathrm{n}$ and the residence measured as $T/\tau_w$.
For a geometrically scaled free transit, widening the mode increases both $T$ and $\tau_w$, leaving $T/\tau_w$ unchanged while reducing the signal per molecule. Improved mode sampling therefore requires longer retention rather than mode widening alone.

We can also ask what sets the time resolution of following a protein's own changing properties, for example its excess polarisability as it aggregates.
If we assume high SNR and unlimited residence, the time required for fractional precision $\epsilon$ becomes sampling-limited rather than noise-limited: $T_\epsilon \sim \ell^2/(2D\epsilon^2)$, with the mode width $\ell$ setting how quickly diffusion supplies independent samples.
For $D=40\,\mu$m$^2$/s, this gives roughly $8$\,ms for a ten per cent readout and $0.8$\,s for one per cent; increasing the effective mode width from 80\,nm to $1\,\mu$m lengthens both by a factor of about 150.
The small mode thus offers a faster clock for tracking slow changes in properties such as excess polarisability.

\begin{figure*}[ht!]
    \centering
    \includegraphics[width=0.8\textwidth]{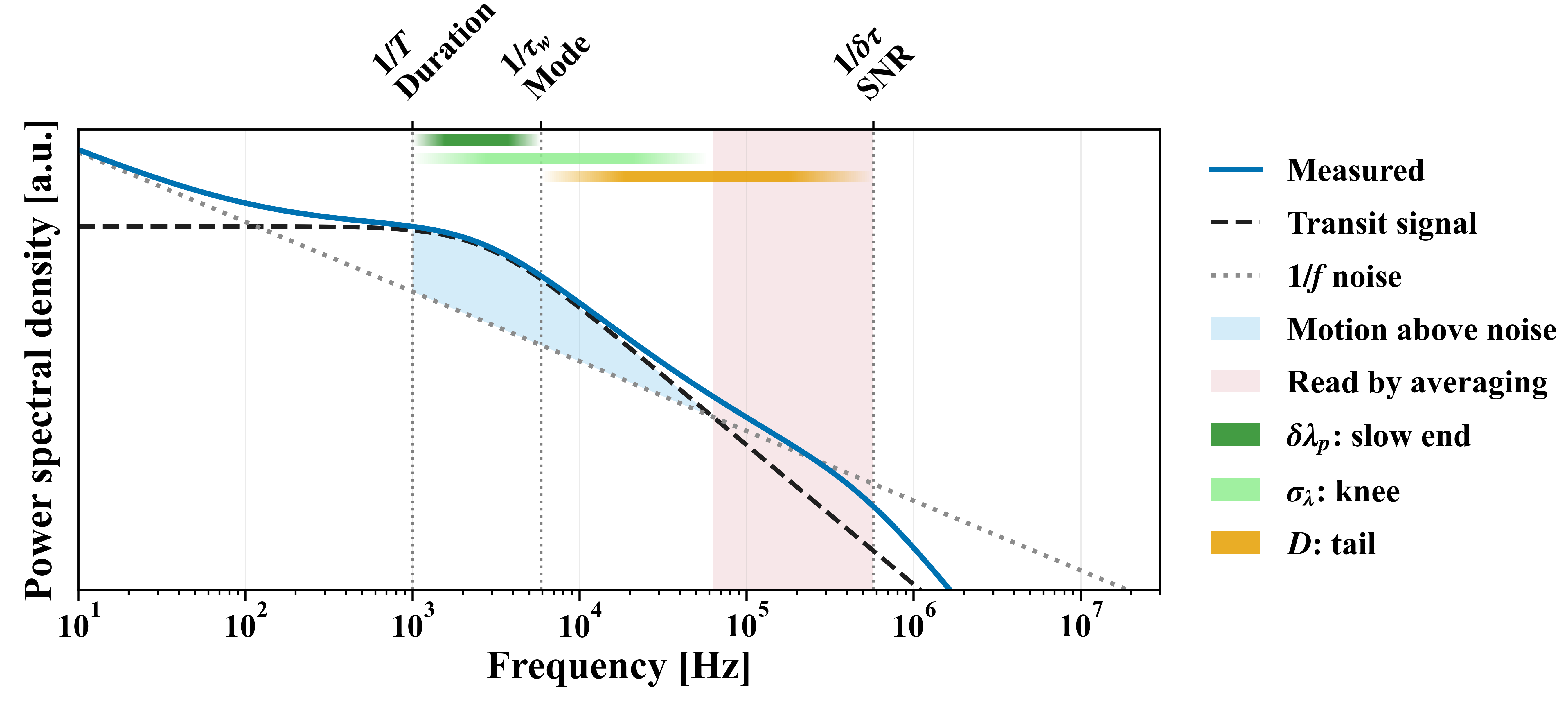}
    \caption{
    \textbf{Motional bandwidth of a transit.}
    Schematic at the reference cell ($D = 40\,\mu$m$^2$/s, SNR~7).
    Black dashed: the transit signal's spectrum, approximately white below the mode-crossing scale and falling as $1/f^2$ above it.
    Grey dotted: detection noise with a $1/f$ spectrum.
    Blue: their sum after the readout's response.
    The top axis marks $1/T$, $1/\tau_w$ and $1/\tau_{\mathrm{step}}$, with $\tau_{\mathrm{step}} = \delta\tau$ of Eq.~\eqref{eq:deltatau-si}.
    Shading marks the motion that stands above the noise spectrum, and the red curve illustrates the recovery of weaker motion through averaging.
    The fading bars give a qualitative guide to the peak, spread and short-lag diffusion readouts, and define no hard estimation cutoffs.
    }
    \label{fig:band}
\end{figure*}

\clearpage
\section{Additional methods}
\label{sec:additional}
\subsection{Mass photometry}
\label{sec:mass}
\begin{figure*}[ht!]
    \centering
    \includegraphics[width=\textwidth]{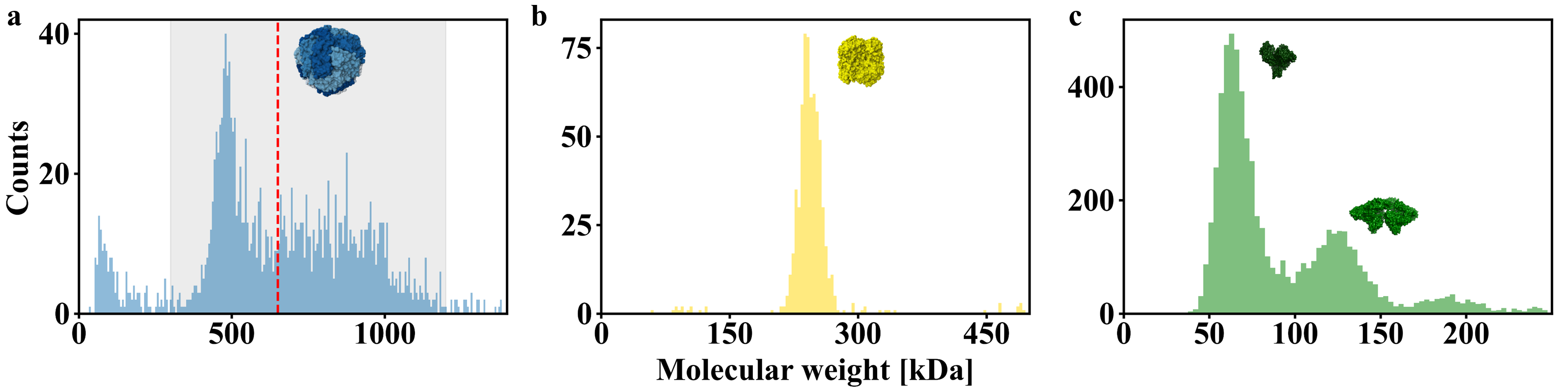}
    \caption{
    \textbf{Verification of protein molecular weights.}
    Mass photometry results for holoferritin (a), catalase (b), and BSA (c).
    The red dashed line in (a) represents the mean molecular weight of holoferritin within the grey region.
    }
    \label{fig:mass}
\end{figure*}

Figure~\ref{fig:mass} shows mass photometry measurements for holoferritin, catalase, and BSA using Refeyn OneMP (Refeyn Ltd). We calibrate the results using protein standards with known masses of 66, 132 and 198~kDa, and analyse them via Refeyn DiscoverMP software. We find that the peak molecular weights of holoferritin, catalase, and BSA are consistent with their nominal molecular weights of 480, 248, and 66\,kDa, respectively. Holoferritin exhibits a broad mass distribution depending on its ferrihydrite core content (Fig.~\ref{fig:mass}a). We find its mean molecular weight is approximately 650\,kDa (red line, Fig.~\ref{fig:mass}a). For BSA, approximately 20$\%$ of the BSA is observed in the dimeric form (Fig.~\ref{fig:mass}c).

\newpage
\bibliography{reference}